\documentclass[11pt,a4paper]{article}

\usepackage[T1]{fontenc}
\usepackage[utf8]{inputenc}
\usepackage{lmodern}
\usepackage{microtype}

\usepackage{amsmath,amssymb,amsthm,mathtools}
\usepackage{bm}
\usepackage{mathrsfs}

\numberwithin{equation}{section}

\usepackage[a4paper,margin=27mm]{geometry}
\usepackage{setspace}
\allowdisplaybreaks

\usepackage{cite}

\usepackage[colorlinks=true,linkcolor=blue,citecolor=blue,urlcolor=blue]{hyperref}

\usepackage{enumitem}
\setlist{nosep}
\usepackage{booktabs}
\usepackage{array}

\newcommand{\Res}{\mathrm{Res}}

\newcommand{\im}{\mathrm{i}}

\newcommand{\Vcal}{\mathcal V}

\newcommand{\order}[1]{\mathcal O\!\left(#1\right)}

\title{\bf Fixed-weight continuation of a celestial Liouville conformal family}
\author{\sf 
Marcin R.~Pi\k{a}tek
\\[4pt]
\small Institute of Physics, University of Szczecin,\\
\small Wielkopolska 15, 70--451 Szczecin, Poland\\[4pt]
\small E-mail: \texttt{marcin.piatek@usz.edu.pl}\\
}
\date{}

\begin{document}
\maketitle

\begin{abstract}
Stieberger, Taylor and Zhu (STZ) represented the scalar factor of the celestial four-gluon MHV amplitude in a spherical 
dilaton-shockwave background by a Liouville one-screening integral. In the semiclassical limit, the two independent periods 
reproduce the two global conformal blocks in the STZ decomposition: an \(s\)-channel block with intermediate weight \(\sigma\) 
and its shadow, 
with intermediate weight \(1-\sigma\). We study the continuation of the \(s\)-channel family associated with \(\sigma\) to finite 
Liouville coupling \(b\), keeping the external celestial weights fixed. Since these weights label the celestial operators, this 
prescription allows us to follow the same external operators as \(b\) varies. The one-screening condition \(\sum_i s_i=1\) 
specifies the classical starting point, but the fixed-weight trajectory generally moves away from the associated Liouville 
resonance divisor at nonzero \(b\).

Using an exact rearrangement of the DOZZ formula, we isolate the screening pole and define a pole-stripped reduced coefficient. 
Its expansion along the fixed-weight trajectory gives an explicit correction \(\kappa_\Delta\) at order \(b^2\). 
We also obtain a closed expression for the leading $1/c_{\mathrm L}$ correction to the Virasoro block at general MHV weights. 
It follows by comparing the fixed-weight 
block with the exact finite-\(b\) screening block on the resonance-preserving trajectory. This comparison leads to an all-level 
identity that resums the correction in terms of derivatives of the Gauss hypergeometric block with respect to its parameters and 
a logarithm of the cross ratio. We check the result against Perlmutter's recursion through levels two, three and four.

Our result gives a controlled continuation of one selected STZ family in a specified DOZZ normalization. It does not identify 
this off-resonance family with a discrete residue of the exact quantum Liouville four-point function, nor does it provide the 
shadow completion or the full celestial four-point amplitude.
\end{abstract}

\newpage
\tableofcontents

\section{Introduction}
Celestial holography describes scattering amplitudes in asymptotically
flat space-time in terms of conformal data on the celestial sphere.
For massless external states, the change from momentum eigenstates to
conformal primary wavefunctions is implemented by a Mellin transform
over the external energies. In four dimensions, the Lorentz group
$\mathrm{SL}(2,\mathbb C)$ acts on the celestial sphere as its global conformal
group, so the resulting celestial amplitudes transform with the
covariance properties of two-dimensional conformal correlators.
Their conformal weights label the external celestial operators
\cite{CheungDeLaFuenteSundrum,PasterskiShao,PasterskiShaoStrominger,PasterskiReview,SAGEXCelestial}.
When we vary a parameter in a proposed celestial description while
keeping the same external operators, it is therefore natural to keep
these weights fixed. This is the motivation for the continuation
studied in this paper. It is a choice of trajectory through the space
of Liouville parameters, not a claim that celestial holography allows
only one possible finite-$b$ continuation.

A particular realization of this idea was proposed by Stieberger, Taylor and Zhu (STZ). In a dilaton background, the scalar part 
of a four-gluon MHV amplitude can be written as a Liouville four-point quantity. In the semiclassical limit, its one-screening 
representation\footnote{A screening representation expresses a correlator through integrated dimension-one Liouville vertex 
operators. Here one insertion supplies the charge required by the Liouville zero-mode condition.} separates into two global 
conformal families, one of which is the shadow of the other \cite{STZ}. The condition
\begin{equation}
 \sum_{i=1}^{4}s_i=1
 \label{eq:intro-STZ-neutrality}
\end{equation}
comes from the charge-neutrality condition of this STZ screening construction. It specifies the kinematic locus relevant to that correspondence. It is not a general neutrality postulate of celestial holography. We keep this relation among the classical celestial weights, but ask what happens when the Liouville coupling is varied while those weights remain unchanged.

For a light Liouville primary with momentum $\alpha=b\rho$, the conformal weight is
\begin{equation}
 h_{\mathrm L}(\rho)=\rho+b^2\rho(1-\rho).
 \label{eq:intro-light-weight}
\end{equation}
Keeping a celestial weight $s$ fixed therefore requires the inverse map $\rho=\rho_b(s)$, defined on the branch that approaches $s$ as $b\to0$. Its expansion begins as $\rho_b(s)=s-b^2s(1-s)+O(b^4)$. As a result, even when $\sum_i s_i=1$, the sum of the corresponding Liouville parameters is generally no longer one. The fixed-weight trajectory leaves the one-screening resonance divisor at order $b^2$.\footnote{The one-screening resonance divisor is the codimension-one
locus in the space of Liouville momenta on which the Liouville
zero-mode neutrality condition is saturated by a single integrated
dual screening operator $V_{1/b}$. This operator has conformal
weight one and therefore preserves Virasoro symmetry after
integration over its insertion point. For a four-point function,
the corresponding condition is
$\sum_{i=1}^{4}\alpha_i=Q-b^{-1}=b$.
In the light parametrization $\alpha_i=bs_i$, it becomes
$\sum_{i=1}^{4}s_i=1$. The analytically continued Liouville
correlator is singular on this locus, and its residue is represented
by the one-screening integral.} 
The question addressed here is what can be said about a selected STZ conformal family along this trajectory.

Finite-$b$ celestial Liouville constructions have been studied from several related directions. Mol derived differential equations for MHV celestial amplitudes and obtained logarithmic corrections in $b^2$, together with a deformation of the celestial OPE \cite{Mol}. In our recent work~\cite{ThreeGluon}, we studied the quantum Liouville deformation of the semiclassical tree-level celestial three-gluon amplitude, starting from the full DOZZ Liouville three-point function, and examined how this deformation is related to the STZ approach~\cite{STZ2}. 

The large-central-charge expansion of Virasoro blocks has also been studied directly. In particular, Bombini, Giusto and Russo derived an explicit representation of the first $1/c$ correction for pairwise equal external weights \cite{BGR}. The MHV weights considered here obey the STZ constraint $\sum_i s_i=1$, but need not occur in equal pairs. Our aim is not to introduce a new general formalism for large-$c$ Virasoro blocks. Rather, we use the exact screening block on a different trajectory in the space of Liouville parameters to derive a compact all-level identity for the first descendant correction at fixed external and internal conformal weights. The question addressed in the present work is therefore more specific: we follow a single four-point STZ family while keeping its external and internal conformal weights fixed.

Our companion work addresses the complementary question of how
the two-family STZ structure emerges from the exact quantum
Liouville four-point function on the resonance divisor
\cite{Companion}. There the external Liouville momenta are continued while preserving $\sum_i\alpha_i=Q-b^{-1}=b$. Two pairs of DOZZ poles approach the internal-momentum contour from opposite sides. Their residues give the two internal momenta $b\sigma$ and $b(1-\sigma)$. The corresponding screening integrals have two independent chiral periods, which give exact finite-$b$ Virasoro blocks. Their single-valued pairing recovers the two-family STZ structure in the singular part of the continued quantum correlator. This result identifies the quantum origin of the two families on the resonance divisor. It does not determine the response away from that divisor.

The two trajectories answer different questions. On the resonance-preserving trajectory, the light Liouville parameters remain proportional to the classical weights and the charge-neutrality condition is exact for every $b$. On the fixed-weight trajectory considered here, the Liouville parameters change according to the inverse map $\rho_b(s)$, so the screening condition is no longer exact. The companion result therefore does not identify our off-resonance family with a discrete residue of the quantum Liouville spectral integral. Conversely, the present calculation does not replace the two-family residue found in the companion analysis.

There is a specific obstruction to expanding the reduced DOZZ coefficient directly at the STZ point. The relevant classical 
triple obeys $S=1$, while the light form of the DOZZ formula contains a factor $\Gamma(S-1)$. A generic expansion that 
differentiates the logarithm of the coefficient is singular there. We resolve this by starting from an exact rearrangement of the 
DOZZ formula, removing the simple pole of the light Gamma-function factor, and then expanding the remaining reduced coefficient 
along the fixed-weight trajectory. The exact DOZZ prefactor is kept separate. This defines $\kappa_\Delta$ in a specified 
normalization, but does not make it an invariant of the full DOZZ constant or a physical OPE coefficient by itself.

A second contribution comes from the Virasoro descendants. Since
\begin{equation}
 c_{\mathrm L}=1+6\left(b+b^{-1}\right)^2,
 \qquad
 \frac{1}{c_{\mathrm L}}=\frac{b^2}{6}+O(b^4),
 \label{eq:intro-central-charge}
\end{equation}
the first correction in $1/c_{\mathrm L}$ enters at the same order as the reduced DOZZ response. We use Perlmutter's global-block expansion of the Virasoro block \cite{Perlmutter}. The comparison with the exact screening block on the resonance-preserving trajectory then gives a closed all-level expression for this $1/c_{\mathrm L}$ correction in terms of derivatives of the global hypergeometric block. We also check its decomposition coefficients through level four.

The rest of the paper is organized as follows. Section~\ref{sec:setup} specifies the celestial weights and the selected STZ family. Section~\ref{sec:dozz} derives the fixed-weight expansion of the reduced DOZZ coefficient. Section~\ref{sec:virasoro} gives the Virasoro correction and compares the two trajectories. Section~\ref{sec:result} combines the DOZZ and Virasoro contributions and explains the scope of the result. We conclude with the implications and limitations of this fixed-weight construction.

\section{Fixed weights and the selected STZ family}
\label{sec:setup}
A celestial gluon operator of dimension $\Delta$ and helicity $\lambda=\pm1$ has weights
\begin{equation}
 h=\frac{\Delta+\lambda}{2},
 \qquad
 \bar h=\frac{\Delta-\lambda}{2}.
\end{equation}
We denote the scalar weight by
\begin{equation}
 s:=\bar h=\frac{\Delta-\lambda}{2},
 \qquad (h,\bar h)=(s+\lambda,s).
 \label{eq:scalarweight}
\end{equation}
The Liouville primary $V_\rho=\exp(2b\rho\phi)$ has equal holomorphic and anti-holomorphic weights
\begin{equation}
 h_{\mathrm L}(\rho)=\rho+b^2\rho(1-\rho).
 \label{eq:lightweight}
\end{equation}
The fixed-weight prescription keeps $s$ constant as $b$ varies. Solving $h_{\mathrm L}(\rho)=s$ on the branch that tends to $\rho=s$ gives
\begin{equation}
 \rho_b(s)=
 \frac{1+b^2-\sqrt{(1+b^2)^2-4b^2s}}{2b^2}
 =s-b^2s(1-s)+\order{b^4}.
 \label{eq:inverseSTZ}
\end{equation}
The fixed-weight choice follows the celestial interpretation of the external data: the numbers $s_i$ are the weights of the operators whose correlator we are trying to continue. We therefore do not let these weights drift with $b$. The relation $\sum_i s_i=1$, on the other hand, is inherited from the STZ one-screening construction. It fixes the starting point of the continuation, but it does not imply that $\sum_i\rho_b(s_i)=1$ at finite $b$.

For the MHV configuration with helicities $(-,-,+,+)$, we distinguish the helicities $\lambda_i$ from the real Mellin labels used by STZ (denoted by $\lambda_i$ in their paper), which we denote here by $\nu_i$. Their constraint is $\sum_{i=1}^4\nu_i=0$, and the scalar weights are
\begin{equation}
 s_1=\frac{1+\im\nu_1}{2},\qquad
 s_2=\frac{1+\im\nu_2}{2},\qquad
 s_3=\frac{\im\nu_3}{2},\qquad
 s_4=\frac{\im\nu_4}{2}.
 \label{eq:MHVweights}
\end{equation}
In particular,
\begin{equation}
 \sum_{i=1}^4s_i=1,
 \qquad
 \sigma:=s_3+s_4=1-s_1-s_2.
 \label{eq:resonance4}
\end{equation}
The selected holomorphic intermediate weight is $\sigma$, so its leading two-dimensional scaling dimension is $2\sigma=\im\nu_3+\im\nu_4$. The STZ four-point result contains this family and a distinct shadow family of weight $1-\sigma$. We retain only the first family in what follows.

For later use define
\begin{equation}
 s_{12}=s_1-s_2,\qquad s_{34}=s_3-s_4.
 \label{eq:weightdiffs}
\end{equation}
In the canonical frame $(z_1,z_2,z_3,z_4)=(\infty,1,x,0)$, the STZ block is
\begin{equation}
 \Vcal^{(0)}_\sigma(x)
 =x^{\sigma-s_3-s_4}\,{}_2F_1\!\left(\sigma-s_{12},\,\sigma+s_{34};\,2\sigma;\,x\right)
 ={}_2F_1\!\left(\sigma-s_{12},\,\sigma+s_{34};\,2\sigma;\,x\right),
 \label{eq:globalblock}
\end{equation}
since $s_3+s_4=\sigma$. Perlmutter's standard block carries the OPE factor $x^\sigma$; the reduced block used here is obtained by dividing that standard block by $x^\sigma$. This matches the normalization of the STZ function $\mathcal K_{34}^{21}$ in 
Eqs.~(45) and (47) of Ref.~\cite{STZ}. The coefficient of this block can be written as a residue of the classical reduced DOZZ factor. To make this relation explicit, introduce
\begin{equation}
 A(a_1,a_2,a_3)=\Gamma(a_1+a_2+a_3-1)H(a_1,a_2,a_3),
 \label{eq:Adef}
\end{equation}
where
\begin{equation}
 H(a_1,a_2,a_3)=
 \frac{\displaystyle\prod_{\mathrm{cyc}}\Gamma(a_1+a_2-a_3)}
 {\Gamma(2a_1)\Gamma(2a_2)\Gamma(2a_3)}.
 \label{eq:Hdef}
\end{equation}
For $a_1+a_2+a_3=1$, the pole residue gives\footnote{
To obtain the residue, we use
$\Gamma(\epsilon)=\epsilon^{-1}-\gamma_E+O(\epsilon)$
and the fact that $H$ is regular at the resonant point for
generic external weights. Hence only the simple pole of the
Gamma function contributes to the residue. The final expression
follows from the STZ relation
$s_1+s_2+\sigma=1$.}
\begin{equation}
 C_\Delta
 =\pi\Res_{\epsilon=0}A(s_1,s_2,\sigma+\epsilon)
 =\pi H(s_1,s_2,\sigma)
 =\pi\frac{\Gamma(1-2s_1)\Gamma(1-2s_2)\Gamma(1-2\sigma)}
 {\Gamma(2s_1)\Gamma(2s_2)\Gamma(2\sigma)}.
 \label{eq:CSTZ}
\end{equation}
This is the coefficient of the selected block in the STZ one-screening decomposition. The shadow coefficient is a separate term, not a second factor multiplying $C_\Delta$. It is obtained from the resonant triple $(1-\sigma,s_3,s_4)$.

\section{Pole-stripped DOZZ data on the fixed-weight trajectory}
\label{sec:dozz}
\subsection{Exact DOZZ factorization and pole stripping}
We now construct the finite-$b$ continuation of the
reduced coefficient in \eqref{eq:CSTZ}. Let
\begin{equation}
 \epsilon:=\rho_1+\rho_2+\rho_3-1,
 \qquad
 r_1:=\rho_1+\rho_2-\rho_3,
 \quad
 r_2:=\rho_2+\rho_3-\rho_1,
 \quad
 r_3:=\rho_3+\rho_1-\rho_2.
 \label{eq:epsr}
\end{equation}
We use $\gamma(x)=\Gamma(x)/\Gamma(1-x)$. In the
standard DOZZ normalization adopted here, the two
cosmological constants are related by Liouville
self-duality,
\begin{equation}
 \pi\widetilde\mu\,\gamma(b^{-2})
 =\bigl[\pi\mu\gamma(b^2)\bigr]^{b^{-2}}.
 \label{eq:dual-mu}
\end{equation}
We also use the dual shift relation of the $\Upsilon_b$
function,
\begin{equation}
 \Upsilon_b(x+b^{-1})
 =\gamma(x/b)b^{2x/b-1}\Upsilon_b(x).
 \label{eq:upsilon-dual-shift}
\end{equation}
In particular, setting $x=b\epsilon-b^{-1}$ gives
\begin{equation}
 \frac{1}{\Upsilon_b(b\epsilon-b^{-1})}
 =\frac{\gamma(\epsilon-b^{-2})\,b^{2\epsilon-2b^{-2}-1}}
 {\Upsilon_b(b\epsilon)}.
 \label{eq:upsilon-pole-shift}
\end{equation}
Using these identities in the exact DOZZ formula
\cite{DornOtto,ZamZam,Teschner}, we obtain the
factorization
\begin{equation}
 C(b\rho_1,b\rho_2,b\rho_3)
 =\mathscr P_b(\boldsymbol\rho)\,
 \mathscr A_b(\boldsymbol\rho),
 \label{eq:exactDOZZsplit}
\end{equation}
with\footnote{
Throughout, we take $b>0$ and, unless stated otherwise,
assume $b^2\notin\mathbb Q$, so that distinct zeros in
the $\Upsilon_b$ lattice do not coincide. Exceptional
values are understood by meromorphic continuation
whenever this is well defined.}
\begin{align}
 \mathscr P_b(\boldsymbol\rho)
 &:=\frac{\pi\widetilde\mu\,\gamma(b^{-2})}{b^5}
 \left[\pi\mu\gamma(b^2)b^{-2b^2}\right]^{-\epsilon}
 \gamma(\epsilon-b^{-2}),
 \label{eq:Pb}\\
 \mathscr A_b(\boldsymbol\rho)
 &:=b^2\,
 \frac{\Upsilon_b'(0)\prod_{i=1}^3\Upsilon_b(2b\rho_i)}
 {\Upsilon_b(b\epsilon)\prod_{j=1}^3\Upsilon_b(br_j)}.
 \label{eq:Ab}
\end{align}
The split is exact; in particular, the factor
$\gamma(\epsilon-b^{-2})$ is retained in
$\mathscr P_b$ and is not expanded. Since
$\Upsilon_b(x)$ has a simple zero at $x=0$,
$\mathscr A_b$ has a simple pole at $\epsilon=0$.
We define its pole-stripped part by
\begin{equation}
 \mathscr R_b(\boldsymbol\rho)
 :=\pi\epsilon\,\mathscr A_b(\boldsymbol\rho),
 \qquad
 C(b\boldsymbol\rho)
 =\frac{\mathscr P_b(\boldsymbol\rho)}{\pi\epsilon}
 \mathscr R_b(\boldsymbol\rho).
 \label{eq:Rbdef}
\end{equation}
This definition fixes the stripping convention directly
from the exact DOZZ rearrangement. It does not assert
that the full DOZZ constant is regular at resonance.
At $\epsilon=0$ it reduces to the exact residue
expression
\begin{equation}
 \left.\mathscr R_b\right|_{\epsilon=0}
 =\pi b\,
 \frac{\prod_{i=1}^3\Upsilon_b(2b\rho_i)}
 {\prod_{j=1}^3\Upsilon_b(br_j)}.
 \label{eq:exactresidue}
\end{equation}

\subsection{Fixed-weight continuation and the \texorpdfstring{small-$b$}{small-b} expansion}
For the selected STZ vertex we take
\begin{equation}
 (s_1,s_2,s_3)\longrightarrow(s_1,s_2,\sigma),
 \qquad
 s_1+s_2+\sigma=1,
 \label{eq:selectedtriple}
\end{equation}
and follow the fixed-weight trajectory
\begin{equation}
 \rho_i(b)=\rho_b(s_i),
 \qquad
 \epsilon_b=\sum_{i=1}^3\rho_b(s_i)-1
 =-b^2U+\order{b^4},
 \qquad
 U:=\sum_{i=1}^3s_i(1-s_i).
 \label{eq:epsb}
\end{equation}
Here $\rho_b(s)$ is determined by keeping the
Liouville conformal weight
$h_b(\rho)=\rho+b^2\rho(1-\rho)$ equal to $s$.

For the MHV weights in \eqref{eq:MHVweights}, put
$\eta:=\nu_1+\nu_2=-(\nu_3+\nu_4)$. Then
\begin{equation}
 U=\frac{2+\nu_1^2+\nu_2^2+\eta^2}{4}
 -\frac{\mathrm{i}\eta}{2},
 \qquad
 \operatorname{Re}U
 =\frac{2+\nu_1^2+\nu_2^2+\eta^2}{4}>0.
 \label{eq:Uexplicit}
\end{equation}
Thus, for real Mellin labels, the fixed-weight trajectory
leaves the three-point screening divisor at order $b^2$
for every MHV configuration. The displacement is
therefore not confined to a special sublocus of the
Mellin parameters.

The small-$b$ expansion of the pole-stripped coefficient
along this trajectory requires some care. Although
$\epsilon_b$ tends to zero as $b\to0$, the exact
expression for $\mathscr R_b$ contains the factor
$\Upsilon_b(b\epsilon_b)$, whose rescaled argument
approaches zero. The fixed-argument asymptotics of
$\Upsilon_b(bu)$ cannot therefore be applied directly
to this factor. We first use an exact shift identity
to replace it by a function with rescaled argument
$1+\epsilon_b$, which remains in a regular
neighbourhood of unity. The full derivation, including
the cancellation of the powers of $b$ and the extraction
of the first correction, is given in
Appendix~\ref{app:fixedweightDOZZ}.

The resulting expansion is
\begin{equation}
 \boxed{
 \mathscr R_b\bigl(
 \rho_b(s_1),\rho_b(s_2),\rho_b(\sigma)
 \bigr)
 =C_\Delta\left[
 1+b^2\kappa_\Delta
 +\order{b^4\log b}
 \right].
 }
 \label{eq:Rbfinal}
\end{equation}
For brevity, we denote the quantity on the left-hand
side by
\begin{equation}
 \mathscr R_\Delta(b):=
 \mathscr R_b\bigl(
 \rho_b(s_1),\rho_b(s_2),\rho_b(\sigma)
 \bigr).
 \label{eq:RDeltaDef}
\end{equation}

Here the first fixed-weight correction is
\begin{equation}
 \kappa_\Delta
 =\gamma_EU-\sum_{i=1}^3s_i(1-s_i)
 \left.
 \partial_{a_i}\log H(a_1,a_2,a_3)
 \right|_{(a_1,a_2,a_3)=(s_1,s_2,\sigma)}.
 \label{eq:kappadef}
\end{equation}
For completeness, at the resonant point we have
\begin{equation}
 r_1=s_1+s_2-\sigma,\qquad
 r_2=s_2+\sigma-s_1,\qquad
 r_3=\sigma+s_1-s_2,
 \label{eq:rres}
\end{equation}
and the logarithmic derivatives entering
\eqref{eq:kappadef} are
\begin{align}
 D_1&:=
 \left.\partial_{a_1}\log H(a_1,a_2,a_3)
 \right|_{\boldsymbol a=(s_1,s_2,\sigma)}
 \nonumber\\
 &=\psi(r_1)-\psi(r_2)+\psi(r_3)-2\psi(2s_1),
 \nonumber\\
 D_2&:=
 \left.\partial_{a_2}\log H(a_1,a_2,a_3)
 \right|_{\boldsymbol a=(s_1,s_2,\sigma)}
 \nonumber\\
 &=\psi(r_1)+\psi(r_2)-\psi(r_3)-2\psi(2s_2),
 \nonumber\\
 D_3&:=
 \left.\partial_{a_3}\log H(a_1,a_2,a_3)
 \right|_{\boldsymbol a=(s_1,s_2,\sigma)}
 \nonumber\\
 &=-\psi(r_1)+\psi(r_2)+\psi(r_3)-2\psi(2\sigma),
 \label{eq:Dderivs}
\end{align}
where $\psi(z)=\Gamma'(z)/\Gamma(z)$ is the digamma
function. Thus
\begin{equation}
 \kappa_\Delta
 =\gamma_EU
 -s_1(1-s_1)D_1
 -s_2(1-s_2)D_2
 -\sigma(1-\sigma)D_3.
\end{equation}

Equation~\eqref{eq:Rbfinal} is a result for the
pole-stripped reduced factor. The exact prefactor
$\mathscr P_b/(\pi\epsilon_b)$ in \eqref{eq:Rbdef},
together with the external operator normalizations,
is not absorbed into $\kappa_\Delta$ and is not
expanded here. This distinction is essential:
$\mathscr R_b$ is the chosen reduced coefficient for
the selected family, not the full finite-$b$ DOZZ
structure constant or a derived quantum OPE
coefficient of the complete celestial theory.

\subsection{Resonant normalization and local pole trajectories}
The pole-stripping prescription has a natural normalization on the resonance divisor. At fixed $b$, taking $\epsilon\to0$ in \eqref{eq:Rbdef} gives the exact residue factor
\begin{equation}
 \mathscr R_b^{\mathrm{res}}(\rho_1,\rho_2,\rho_3)
 :=\lim_{\epsilon\to0}\mathscr R_b(\boldsymbol\rho)
 =\pi b\,
 \frac{\prod_{i=1}^{3}\Upsilon_b(2b\rho_i)}
 {\prod_{j=1}^{3}\Upsilon_b(br_j)},
 \qquad \sum_i\rho_i=1.
 \label{eq:RresExact}
\end{equation}
Consequently,
\begin{equation}
 \Res_{\epsilon=0} C(b\boldsymbol\rho)
 =\frac{\mathscr P_b(\boldsymbol\rho)|_{\epsilon=0}}{\pi}
 \mathscr R_b^{\mathrm{res}}(\boldsymbol\rho).
 \label{eq:DOZZresExact}
\end{equation}
This is the exact DOZZ residue associated with the one-screening condition
\begin{equation}
 \sum_i\alpha_i=Q-\frac1b=b,
 \qquad \alpha_i=b\rho_i,
 \qquad \sum_i\rho_i=1.
 \label{eq:screening3}
\end{equation}
On this locus the residue has an independent Coulomb-gas interpretation: the zero-mode constraint is saturated by one insertion of the $V_{1/b}$ screening operator. The same resonance condition underlies the one-screening representation used in the STZ construction \cite{STZ,Companion}.

For the selected triple $(s_1,s_2,\sigma)$, the resonant trajectory keeps $\rho_i=s_i$ and hence $\epsilon=0$ at every $b$. The exact simplification of \eqref{eq:RresExact} uses both the reflection identity
\begin{equation}
 \Upsilon_b(x)=\Upsilon_b(Q-x),
 \qquad Q=b+b^{-1},
 \label{eq:upsilon-reflection}
\end{equation}
and the dual shift relation \eqref{eq:upsilon-dual-shift}. On the resonance surface,
\begin{equation}
 r_1=1-2s_3,\qquad
 r_2=1-2s_1,\qquad
 r_3=1-2s_2,
 \qquad r_1+r_2+r_3=1.
 \label{eq:r-resonant-permutation}
\end{equation}
For example, reflection followed by the dual shift gives
\begin{align}
 \Upsilon_b(2bs_1)
 &=\Upsilon_b(Q-2bs_1)
 =\Upsilon_b\bigl(b^{-1}+br_2\bigr)
 \nonumber\\
 &=\gamma(r_2)b^{2r_2-1}\Upsilon_b(br_2).
 \label{eq:upsilon-resonant-factor}
\end{align}
The analogous identities for $s_2$ and $s_3$ involve $r_3$ and $r_1$, respectively. Multiplying them and using $r_1+r_2+r_3=1$ yields
\begin{equation}
 \frac{\prod_{i=1}^{3}\Upsilon_b(2bs_i)}
 {\prod_{j=1}^{3}\Upsilon_b(br_j)}
 =b^{-1}\prod_{j=1}^{3}\gamma(r_j)
 =b^{-1}\prod_{i=1}^{3}\gamma(1-2s_i).
 \label{eq:upsilon-resonant-ratio}
\end{equation}
Substitution into \eqref{eq:RresExact} gives the exact identity
\begin{equation}
 \mathscr R_b^{\mathrm{res}}(s_1,s_2,\sigma)
 =\pi\prod_{i=1}^{3}\gamma(1-2s_i)
 =C_\Delta.
 \label{eq:RresExpansion}
\end{equation}
Thus the pole-stripped reduced coefficient has no finite-$b$ correction on this resonant trajectory in the chosen normalization. This exact statement is stronger than the cancellation of the first few terms in its small-$b$ expansion.
The fixed-weight trajectory is different: it keeps all three conformal weights $(s_1,s_2,\sigma)$ fixed and therefore uses $\rho_i=\rho_b(s_i)$, for which $\epsilon_b=-b^2U+\order{b^4}$. To identify the local displacement from the pole of this three-point vertex, keep the two external weights fixed and impose the exact one-screening condition on the first DOZZ factor. Its internal Liouville parameter must then be
\begin{equation}
 \rho_{\mathrm{pole}}(b):=1-\rho_b(s_1)-\rho_b(s_2)
 =\sigma+b^2\bigl[s_1(1-s_1)+s_2(1-s_2)\bigr]
 +\order{b^4}.
 \label{eq:rhopole}
\end{equation}
The corresponding internal conformal weight is
\begin{equation}
 h_{\mathrm{pole}}(b):=h_{\mathrm L}(\rho_{\mathrm{pole}}(b))
 =\sigma+b^2U+\order{b^4},
 \label{eq:hpole}
\end{equation}
where $U$ is defined in \eqref{eq:epsb}. Thus the exact screening pole moves away from the fixed internal weight $\sigma$ as soon as $b\ne0$. Equivalently, the fixed-weight internal parameter $\rho_b(\sigma)$ and the pole-tracking parameter $\rho_{\mathrm{pole}}(b)$ differ by
\begin{equation}
 \rho_{\mathrm{pole}}(b)-\rho_b(\sigma)
 =b^2U+\order{b^4}.
 \label{eq:rhoPoleSeparation}
\end{equation}
For completeness, the cancellation in the resonant Upsilon ratio can be seen directly. On $\rho_1+\rho_2+\rho_3=1$ one has
\begin{equation}
 r_1=1-2\rho_3,\qquad r_2=1-2\rho_1,
 \qquad r_3=1-2\rho_2,
\end{equation}
and hence
\begin{equation}
 \sum_{i=1}^{3}2\rho_i(1-2\rho_i)
 -\sum_{j=1}^{3}r_j(1-r_j)=0.
 \label{eq:resonantUpsilonCancellation}
\end{equation}
This proves that the explicit order-$b^2$ term in the resonant Upsilon ratio cancels identically. For completeness, the residue along the moving screening locus can therefore be expanded using only the variation of the arguments of $H$:
\begin{equation}
 \begin{aligned}
 \mathscr R_{\Delta,\mathrm{pole}}^{\mathrm{res}}(b)
 &: =\mathscr R_b^{\mathrm{res}}
 \bigl(\rho_b(s_1),\rho_b(s_2),\rho_{\mathrm{pole}}(b)\bigr)\\
 &=C_\Delta\left[1+b^2\kappa_{\mathrm{pole}}
 +\order{b^4\log b}\right],
 \end{aligned}
 \label{eq:RpoleExpansion}
\end{equation}
with
\begin{equation}
 \kappa_{\mathrm{pole}}
 =-s_1(1-s_1)D_1-s_2(1-s_2)D_2
 +\bigl[s_1(1-s_1)+s_2(1-s_2)\bigr]D_3.
 \label{eq:kappapole}
\end{equation}
Here $D_i$ are the logarithmic derivatives in \eqref{eq:Dderivs}. The distinction between the two paths can be summarized as
\begin{equation}
\begin{array}{c|c|c}
 & \text{fixed-weight path} & \text{local vertex-pole path}\\ \hline
\rho_3 & \rho_b(\sigma) & 1-\rho_b(s_1)-\rho_b(s_2)\\
\epsilon & -b^2U+\order{b^4} & 0\\
h_{\mathrm L}(\rho_3) & \sigma & \sigma+b^2U+\order{b^4}
\end{array}
\label{eq:twoTrajectories}
\end{equation}
The two coefficients therefore describe different local paths through the DOZZ parameter space: $\kappa_\Delta$ keeps all three conformal weights fixed and leaves the screening divisor, whereas $\kappa_{\mathrm{pole}}$ keeps the two external weights fixed and adjusts the internal parameter so that this one three-point vertex remains on its pole. This local vertex-pole trajectory must not be confused with the global resonance-preserving trajectory of Ref.~\cite{Companion}, where all four light Liouville parameters are kept in the form $\alpha_i=bs_i$ and the full four-point screening condition is maintained. Accordingly, $\kappa_{\mathrm{pole}}$ is not the residue coefficient obtained in that companion analysis.

The two local trajectories considered here are related by
\begin{equation}
 \kappa_\Delta-\kappa_{\mathrm{pole}}
 =U\bigl(\gamma_E-D_3\bigr).
 \label{eq:kappaPathDifference}
\end{equation}
The coefficient $\kappa_\Delta$ is therefore a trajectory-response coefficient, not an intrinsic quantum correction to the on-resonance screening residue. The latter is defined only along the moving pole trajectory and has a different expansion.

There is a related normalization issue. The exact DOZZ constant is unchanged under a redistribution of a nonvanishing analytic factor between the two pieces of the split,
\begin{equation}
 \mathscr P_b\longrightarrow\frac{\mathscr P_b}{F_b},
 \qquad
 \mathscr A_b\longrightarrow F_b\mathscr A_b,
 \qquad F_b(0,\boldsymbol\rho)=1.
 \label{eq:splitAmbiguity}
\end{equation}
Such a transformation leaves the exact DOZZ function and its residue at $\epsilon=0$ unchanged. If
\begin{equation}
 F_b(\epsilon,\boldsymbol\rho)
 =1+\epsilon f_0(\boldsymbol\rho)+\order{\epsilon^2,b^2\epsilon},
 \label{eq:Fexpansion}
\end{equation}
then along the fixed-weight path it changes
\begin{equation}
 \kappa_\Delta\longrightarrow
 \kappa_\Delta-U f_0(s_1,s_2,\sigma).
 \label{eq:kappaScheme}
\end{equation}
The exact rearrangement in Eq.~(2.16) of Ref.~\cite{OurDOZZ}, reproduced in \eqref{eq:exactDOZZsplit}--\eqref{eq:Ab}, fixes this 
redistribution convention and hence fixes the value quoted in \eqref{eq:kappadef}. The coefficient is therefore unambiguous 
within the adopted DOZZ normal form, but it is not determined by the on-resonance residue alone. A physical identification of 
this off-resonance continuation requires an additional sewing or normalization condition.

For the four external MHV weights, the same distinction appears directly in the screening constraint. Although $\sum_i s_i=1$, 
the fixed-weight inverse map gives
\begin{equation}
 \sum_{i=1}^{4}\rho_b(s_i)
 =1-b^2U_4+\order{b^4},
 \qquad U_4:=\sum_{i=1}^{4}s_i(1-s_i),
 \label{eq:fourScreeningDeparture}
\end{equation}
so the exact four-point one-screening locus is also left at order $b^2$. For real Mellin labels,
\begin{equation}
 \operatorname{Re}U_4=
 \frac{2+\nu_1^2+\nu_2^2+\nu_3^2+\nu_4^2}{4}>0,
 \label{eq:U4positive}
\end{equation}
and this departure is likewise generic. The finite-$b$ object considered here is thus a controlled off-resonance continuation of the selected classical family, not an exact finite-$b$ one-screening correlator.

\section{The Virasoro block at large central charge}
\label{sec:virasoro}
\subsection{\texorpdfstring{Large-$c_{\mathrm L}$}{Large-cL} expansion and Perlmutter decomposition}
We now consider the Virasoro block of the selected light representation,
keeping all external and internal conformal weights fixed. 
Its large-central-charge expansion is
\begin{equation}
 \Vcal_\sigma(x;c_{\mathrm L})
 =\Vcal_\sigma^{(0)}(x)
 +\frac{1}{c_{\mathrm L}}\Vcal_\sigma^{[1]}(x)
 +\order{c_{\mathrm L}^{-2}}.
 \label{eq:blockexp}
\end{equation}
We use the reduced-block convention of STZ. In Perlmutter's standard
$s$-channel block the leading OPE factor is $x^{h_{\mathrm{int}}}$;
the external kinematic prefactor in the frame $(\infty,1,x,0)$ supplies
$x^{-h_3-h_4}$. The reduced global block therefore carries the factor
$x^{h_{\mathrm{int}}-h_3-h_4}$. At the classical STZ point,
$h_{\mathrm{int}}=\sigma=s_3+s_4$, this factor is unity, and the leading
term is the reduced global block $\Vcal_\sigma^{(0)}(x)$ defined in
\eqref{eq:globalblock}.
In the Liouville application,
\begin{equation}
 c_{\mathrm L}=1+6(b+b^{-1})^2
 =\frac{6}{b^2}+13+6b^2,
 \qquad
 \frac{1}{c_{\mathrm L}}=\frac{b^2}{6}+\order{b^4}.
 \label{eq:largec-b}
\end{equation}
Thus the first correction in \eqref{eq:blockexp} is also the complete
order-$b^2$ correction at fixed conformal weights.

Perlmutter's global decomposition expresses this correction as a sum of
shifted global blocks \cite{Perlmutter}:
\begin{equation}
 \begin{aligned}
 \Vcal_\sigma^{[1]}(x)
 =\sum_{q=2}^{\infty}&\chi_q^{[1]}(\boldsymbol s,\sigma)\,x^q\\[-2pt]
 &\times{}_2F_1\!\left(
 \sigma+q-s_{12},\,
 \sigma+q+s_{34};\,2\sigma+2q;\,x
 \right).
 \end{aligned}
 \label{eq:V1all}
\end{equation}
The coefficients $\chi_q^{[1]}$ are the leading large-$c$ parts of the
global-decomposition coefficients $\chi_q(c)$:
\begin{equation}
 \chi_q^{[1]}(\boldsymbol s,\sigma)
 :=\lim_{c\to\infty}c\,
 \chi_q(c;\boldsymbol h,\sigma),
 \qquad q\geq2.
 \label{eq:chiDef}
\end{equation}
The central charge in this definition is the variable $c$ of the
Perlmutter recursion; in the Liouville application it is set to
$c=c_{\mathrm L}$. The sum in \eqref{eq:V1all} is initially defined in the
OPE disk $|x|<1$. Values outside this disk are obtained by analytic
continuation of the resulting block.

We fix the ordering of the external weights by using Perlmutter's frame
$(\infty,1,x,0)$:
\begin{equation}
 \boldsymbol h=(h_1,h_2,h_3,h_4)
 =(s_1,s_2,s_3,s_4).
 \label{eq:PerlmutterWeights}
\end{equation}
Our conventions for the differences are
\begin{equation}
 \begin{aligned}
 h_{12}&:=h_2-h_1=-s_{12},
 &h_{34}&:=h_3-h_4=s_{34},\\
 s_{12}&:=s_1-s_2,
 &s_{34}&:=s_3-s_4.
 \end{aligned}
 \label{eq:weight-differences}
\end{equation}
These conventions give the upper hypergeometric parameters in
\eqref{eq:V1all}. The two upper parameters may of course be interchanged;
we will use the order adapted to the classical block below.

For clarity, we spell out the iterated form of the recursion
that determines $\chi_q^{[1]}$. Let
\begin{equation}
 \Delta h^{(\ell)}:=\sum_{r=1}^{\ell}m_rn_r,
 \qquad \Delta h^{(0)}:=0.
 \label{eq:delta-h-chain}
\end{equation}
Then
\begin{equation}
\begin{aligned}
 \chi_q^{[1]}={}&
 \sum_{j=1}^{\lfloor q/2\rfloor}
 \sum_{\substack{m_\ell\geq1,\ n_\ell\geq2\\
                  \sum_{\ell=1}^{j}m_\ell n_\ell=q}}
 R_{m_1n_1}(\boldsymbol h,\sigma)
 \\
 &\times\prod_{\ell=2}^{j}
 \frac{
 R_{m_\ell n_\ell}
   (\boldsymbol h,\sigma+\Delta h^{(\ell-1)})
 }{
 c_{m_{\ell-1}n_{\ell-1}}
   (\sigma+\Delta h^{(\ell-2)})
 -c_{m_\ell n_\ell}
   (\sigma+\Delta h^{(\ell-1)})
 }.
\end{aligned}
\label{eq:chiAllLevel}
\end{equation}
Here $R_{mn}(\boldsymbol h,h_p)$ and $c_{mn}(h_p)$ are, respectively, the
residues and the degenerate central charges in the $c$-recursion of
Ref.~\cite{Perlmutter}; the recursion conventions used below are summarized in
Appendix~\ref{app:virasoro-details}. The first factor in each chain is the
large-$c$ part of the first recursion step. Every subsequent factor is
evaluated at a finite degenerate central charge. This is why chains with
more than one step also contribute to the coefficient of $1/c$.

The first few coefficients illustrate this structure:
\begin{align}
 \chi_2^{[1]}&=R_{12},\\
 \chi_3^{[1]}&=R_{13},\\
 \chi_4^{[1]}&=R_{14}+R_{22}
 +\frac{
 R_{12}(\boldsymbol h,\sigma)
 R_{12}(\boldsymbol h,\sigma+2)
 }{
 c_{12}(\sigma)-c_{12}(\sigma+2)
 }.
 \label{eq:chiLow}
\end{align}
The last term in $\chi_4^{[1]}$ is the first contribution from a two-step
recursion chain.

\subsection{A direct level-two check from the Virasoro algebra}
It is useful to check the normalization of the first coefficient directly
from the Virasoro algebra. At level two, the unique quasi-primary orthogonal
to the global descendant $L_{-1}^2|\sigma\rangle$ is
\begin{equation}
 |Q_2\rangle=
 \left(L_{-2}-\frac{3}{2(2\sigma+1)}L_{-1}^2\right)
 |\sigma\rangle.
 \label{eq:Q2}
\end{equation}
In the basis $\{L_{-2}|\sigma\rangle,L_{-1}^2|\sigma\rangle\}$, the Gram
matrix is
\begin{equation}
 G^{(2)}=
 \begin{pmatrix}
  c/2+4\sigma&6\sigma\\
  6\sigma&4\sigma(2\sigma+1)
 \end{pmatrix},
 \qquad
 \langle Q_2|Q_2\rangle=\frac c2+\order{c^0}.
 \label{eq:Gram2}
\end{equation}
The Ward identities in the frame $(\infty,1,x,0)$ determine the two
normalized three-point matrix elements of $Q_2$. With the STZ
$\mathcal K^{21}_{34}$ ordering and the external weights
$\boldsymbol h=(s_1,s_2,s_3,s_4)$, they are
\begin{align}
 \beta_{12}&:=\sigma+2s_2-s_1
 -\frac{3(\sigma+s_2-s_1)(\sigma+s_2-s_1+1)}
 {2(2\sigma+1)},
 \label{eq:beta12}\\
 \beta_{34}&:=\sigma+2s_3-s_4
 -\frac{3(\sigma+s_3-s_4)(\sigma+s_3-s_4+1)}
 {2(2\sigma+1)}.
 \label{eq:beta34}
\end{align}
Dividing the product of the two matrix elements by the leading norm gives
\begin{equation}
 \chi_2^{[1]}=2\beta_{12}\beta_{34}=R_{12}.
 \label{eq:chi2}
\end{equation}
This direct calculation fixes the normalization of the large-$c$
correction and agrees with the first residue in the Perlmutter recursion.
Using \eqref{eq:largec-b}, the level-two contribution to the block at
small $b$ is therefore
\begin{align}
 \Vcal_{\sigma,q=2}^{(b)}(x)
 ={}&\frac{b^2}{3}\beta_{12}\beta_{34}\,x^2
 {}_2F_1\!\left(
 \sigma+2-s_{12},\,
 \sigma+2+s_{34};\,2\sigma+4;\,x
 \right)
 +\order{b^4}.
 \label{eq:level2b}
\end{align}
The details of the level-two Gram-matrix and Ward-identity calculation are
given in Appendix~\ref{app:level-two}.

\subsection{Comparison with the block on the resonance divisor}
\label{subsec:allLevelComparison}

We now compare the fixed-weight block with the block obtained by keeping
the light Liouville parameters fixed. In the latter case the screening
condition is preserved, while the conformal weights vary with $b$. This
comparison separates the contribution of Virasoro descendants from the
change of the global block caused by the varying weights.

Put
\begin{equation}
 t:=b^2,\qquad
 u_i:=s_i(1-s_i),\qquad
 u_\sigma:=\sigma(1-\sigma).
 \label{eq:path-variables}
\end{equation}
The resonance-preserving weights are
\begin{equation}
 h_i(t)=s_i+t u_i,
 \qquad
 h_{\mathrm{int}}(t)=\sigma+t u_\sigma.
 \label{eq:path-resonant-weights}
\end{equation}
We use the reduced block obtained by multiplying Perlmutter's standard
$s$-channel block by the external kinematic factor
$x^{-h_3-h_4}$. Its leading OPE power is therefore
$x^{h_{\mathrm{int}}-h_3-h_4}$. At the classical STZ point,
$h_3+h_4=s_3+s_4=\sigma$, so this factor removes the standard
leading power $x^\sigma$ and leaves a reduced block with unit leading
coefficient. For general weights in the frame $(\infty,1,x,0)$,
the reduced global block is
\begin{equation}
 \begin{aligned}
 \mathcal G_{\mathrm{glob}}
 (x;\boldsymbol h,h_{\mathrm{int}})
 :={}&x^{h_{\mathrm{int}}-h_3-h_4}\\
 &\quad\times{}_2F_1\!\left(
 h_{\mathrm{int}}+h_3-h_4,\,
 h_{\mathrm{int}}+h_2-h_1;
 2h_{\mathrm{int}};x
 \right).
 \end{aligned}
 \label{eq:general-global-block}
\end{equation}
Using the MHV constraint
\begin{equation}
 s_1+s_2+s_3+s_4=1,
 \qquad
 \sigma=s_3+s_4=1-s_1-s_2,
 \label{eq:MHV-sigma-constraint}
\end{equation}
the classical global block reduces to
\begin{equation}
 \phi_\sigma(x):={}_2F_1(A,B;C;x),
 \qquad
 A:=2s_3,\quad B:=1-2s_1,\quad C:=2\sigma.
 \label{eq:phiABC}
\end{equation}
Equivalently, $A=\sigma+s_{34}$ and $B=\sigma-s_{12}$. This is the same
hypergeometric function as in \eqref{eq:V1all}, with its two upper
parameters written in the opposite order.

We define the variation of the full global block along the
resonance-preserving path by
\begin{equation}
 \mathcal D_{\mathrm{wt}}\phi_\sigma(x)
 :=\left.
 \frac{d}{dt}
 \mathcal G_{\mathrm{glob}}
 (x;\boldsymbol h(t),h_{\mathrm{int}}(t))
 \right|_{t=0}.
 \label{eq:Dwt-definition}
\end{equation}
Thus $\mathcal D_{\mathrm{wt}}$ differentiates both the leading power of
$x$ and the hypergeometric function. To display the latter contribution
separately, let $\partial_A$, $\partial_B$ and $\partial_C$ denote
parameter derivatives of ${}_2F_1(A,B;C;x)$, and set
\begin{equation}
 \begin{aligned}
 \mathcal D_{\mathrm{hyp}}\phi_\sigma
 :={}&2s_3(1-\sigma)\,\partial_A\phi_\sigma
 +2\sigma s_2\,\partial_B\phi_\sigma\\
 &+2\sigma(1-\sigma)\,\partial_C\phi_\sigma.
 \end{aligned}
 \label{eq:Dhyp-definition}
\end{equation}
The derivatives of the exponent and of the three hypergeometric parameters
are
\begin{align}
 \left.\frac{d}{dt}(h_{\mathrm{int}}-h_3-h_4)\right|_{t=0}
 &=u_\sigma-u_3-u_4=-2s_3s_4,
 \nonumber\\
 \dot A&=u_\sigma+u_3-u_4=2s_3(1-\sigma),
 \nonumber\\
 \dot B&=u_\sigma+u_2-u_1=2\sigma s_2,
 \nonumber\\
 \dot C&=2u_\sigma=2\sigma(1-\sigma).
 \label{eq:global-parameter-variations}
\end{align}
The chain rule consequently gives
\begin{equation}
 \mathcal D_{\mathrm{wt}}\phi_\sigma(x)
 =-2s_3s_4\log x\,\phi_\sigma(x)
 +\mathcal D_{\mathrm{hyp}}\phi_\sigma(x).
 \label{eq:Dwt-explicit}
\end{equation}
A derivation of these variations is included in Appendix~\ref{app:global-variation}.

At fixed weights, the reduced Virasoro block has the expansion
\begin{equation}
 \mathcal F_\sigma^{\mathrm{FW}}(x)
 =\phi_\sigma(x)
 +\frac{t}{6}\mathcal V_\sigma^{[1]}(x)
 +O(t^2).
 \label{eq:FW-block-path}
\end{equation}
Along the resonance-preserving path, the global block also varies. The
first $1/c_{\mathrm L}$ correction is nevertheless the same function
$\mathcal V_\sigma^{[1]}$ evaluated at the classical weights: changing its
arguments by $O(t)$ changes its contribution only at order $t^2$. The
chain rule therefore yields
\begin{equation}
 \mathcal F_\sigma^{\mathrm{RP}}(x)
 =\phi_\sigma(x)
 +t\left[
 \mathcal D_{\mathrm{wt}}\phi_\sigma(x)
 +\frac16\mathcal V_\sigma^{[1]}(x)
 \right]+O(t^2).
 \label{eq:RP-block-path}
\end{equation}

The one-screening construction gives the normalized finite-$b$ block
in closed form. Its period representation and its identification as an
exact Virasoro block are derived explicitly in
Appendix~\ref{app:global-variation}; the same representation is also
used in the companion analysis \cite{Companion}:
\begin{equation}
 \mathcal F_\sigma^{\mathrm{RP}}(x)
 =x^{-2ts_3s_4}(1-x)^{-2ts_2s_3}\phi_\sigma(x).
 \label{eq:exact-RP-block}
\end{equation}
Thus the comparison below uses an exact finite-$b$ Virasoro block,
not merely a function with the required leading OPE exponent. Expanding
\eqref{eq:exact-RP-block} to first order in $t$ and comparing with
\eqref{eq:RP-block-path} gives
\begin{equation}
 \boxed{
 \frac16\mathcal V_\sigma^{[1]}(x)
 +\mathcal D_{\mathrm{wt}}\phi_\sigma(x)
 =-2\bigl[s_3s_4\log x+s_2s_3\log(1-x)\bigr]
 \phi_\sigma(x).
 }
 \label{eq:all-level-weight-identity}
\end{equation}
Using \eqref{eq:Dwt-explicit}, the terms proportional to $\log x$
cancel, and we obtain
\begin{equation}
 \boxed{
 \frac16\mathcal V_\sigma^{[1]}(x)
 +\mathcal D_{\mathrm{hyp}}\phi_\sigma(x)
 =-2s_2s_3\log(1-x)\,\phi_\sigma(x).
 }
 \label{eq:all-level-hypergeom-identity}
\end{equation}
Equivalently, the complete first descendant correction is
\begin{equation}
 \boxed{
 \mathcal V_\sigma^{[1]}(x)
 =-6\mathcal D_{\mathrm{hyp}}\phi_\sigma(x)
 -12s_2s_3\log(1-x)\,\phi_\sigma(x).
 }
 \label{eq:V1-closed-form}
\end{equation}
This is an all-level resummation of the global-block series
\eqref{eq:V1all}. The identity holds in the OPE disk\footnote{The OPE
disk is the region $|x|<1$ in which the operator product expansion around
$x=0$ converges.} $|x|<1$ for generic weights and extends by analytic
continuation wherever both sides are defined. It does not state that the
fixed-weight and resonance-preserving blocks are equal. Rather, it
expresses the common Virasoro descendant correction in terms of the
variation of the global block along the resonance-preserving path and the
known screening-period prefactor.

\paragraph{Checks against the Perlmutter recursion through level four.}
The coefficients $\chi_q^{[1]}$ in \eqref{eq:V1all} multiply shifted global
blocks. They cannot be read off directly as the coefficients of $x^q$ in
the Taylor expansion of $\mathcal V_\sigma^{[1]}$, since every lower shifted
block also contributes at higher powers of $x$. We therefore convert the
Taylor series into the shifted-global-block basis by a triangular
subtraction. The details are given in Appendix~\ref{app:triangular-checks}.
Writing
\begin{equation}
 \phi_\sigma(x)=\sum_{n=0}^{\infty}a_nx^n,
 \qquad
 a_n=\frac{(A)_n(B)_n}{(C)_n n!},
 \label{eq:phi-series-coefficients}
\end{equation}
and denoting the coefficient of $x^n$ in
$\mathcal V_\sigma^{[1]}(x)$ by $v_n$, the first three global-decomposition
coefficients are
\begin{align}
 \chi_2^{[1]}&=v_2,
 \nonumber\\
 \chi_3^{[1]}&=v_3-
 \chi_2^{[1]}\frac{(A+2)(B+2)}{C+4},
 \nonumber\\
 \chi_4^{[1]}&=v_4
 -\chi_2^{[1]}
 \frac{(A+2)_2(B+2)_2}{2(C+4)_2}
 -\chi_3^{[1]}
 \frac{(A+3)(B+3)}{C+6}.
 \label{eq:chi-triangular-checks}
\end{align}
Substituting the MHV constraint and the definitions of $s_{12}$ and
$s_{34}$ gives
\begin{align}
 \chi_2^{[1]}&=2\beta_{12}\beta_{34}=R_{12},
 \label{eq:chi2-recursion-check}\\
 \chi_3^{[1]}&=R_{13}
 =\frac{2s_3s_4s_{12}s_{34}
 \left(s_{12}^{2}+\sigma^{2}+\sigma-1\right)}
 {\sigma(\sigma+1)^2(\sigma+2)},
 \label{eq:chi3-recursion-check}\\
 \chi_4^{[1]}&=R_{14}+R_{22}
 +\frac{
 R_{12}(\boldsymbol h,\sigma)
 R_{12}(\boldsymbol h,\sigma+2)
 }{
 c_{12}(\sigma)-c_{12}(\sigma+2)
 }
 \nonumber\\
 &=-\frac{3s_3s_4
 \left(3s_{34}^{2}+\sigma^{2}+4\sigma+3\right)}
 {4\sigma(\sigma+3)(2\sigma+1)(2\sigma+3)^2(2\sigma+5)}
 \nonumber\\[-2pt]
 &\quad\times\Big[
 5s_{12}^{4}+10s_{12}^{2}\sigma^{2}+20s_{12}^{2}\sigma
 -5s_{12}^{2}
 +\sigma^{4}+4\sigma^{3}+\sigma^{2}-6\sigma
 \Big].
 \label{eq:chi4-recursion-check}
\end{align}
Here $R_{mn}$ and $c_{mn}$ are the residue and degenerate-central-charge
data in Perlmutter's $c$-recursion. At level four, the two one-step
contributions are $(m,n)=(1,4)$ and $(2,2)$, while the two-step contribution
comes from the chain $(1,2)\to(1,2)$. The agreement of
\eqref{eq:chi2-recursion-check}--\eqref{eq:chi4-recursion-check} with
\eqref{eq:chiLow} checks both the normalization and the ordering of the
external operators beyond the level-two calculation.

\section{The selected \texorpdfstring{finite-$b$}{finite-b} family}
\label{sec:result}

We now state the result within the fixed-weight, pole-stripped prescription. The reduced contribution of the selected primary family is defined by
\begin{equation}
 \mathfrak B_{\sigma,\mathrm{red}}^{(b)}(x,\bar x)
 :=\mathscr R_\Delta(b)
 \Vcal_\sigma(x;c_{\mathrm L})
 \bar\Vcal_\sigma(\bar x;c_{\mathrm L}).
 \label{eq:Bdef}
\end{equation}
The antiholomorphic block is obtained by replacing $x$ with $\bar x$ and using $\bar s_i=s_i$ and $\bar\sigma=\sigma$, since the 
Liouville primaries are scalars. Thus the bar denotes the antiholomorphic block, not complex conjugation of the parameters. 
Combining \eqref{eq:Rbfinal}, \eqref{eq:blockexp} and \eqref{eq:intro-central-charge}, we obtain
\begin{equation}
 \boxed{
 \begin{aligned}
 \mathfrak B_{\sigma,\mathrm{red}}^{(b)}(x,\bar x)
 =C_\Delta\Bigg\{&
 \Vcal_\sigma^{(0)}(x)\bar\Vcal_\sigma^{(0)}(\bar x)
 +b^2\Bigg[
 \kappa_\Delta\Vcal_\sigma^{(0)}(x)\bar\Vcal_\sigma^{(0)}(\bar x)
 \\
 &\quad+\frac16\Big(
 \Vcal_\sigma^{[1]}(x)\bar\Vcal_\sigma^{(0)}(\bar x)
 +\Vcal_\sigma^{(0)}(x)\bar\Vcal_\sigma^{[1]}(\bar x)
 \Big)
 \Bigg]\Bigg\}
 +\order{b^4\log b}.
 \end{aligned}}
 \label{eq:mainresult}
\end{equation}
The first term in the square bracket is the fixed-weight correction to the pole-stripped reduced coefficient. The second is the cross-ratio-dependent contribution of Virasoro descendants. The latter is determined by conformal symmetry once the selected representation and the external weights have been specified.

Equation~\eqref{eq:mainresult} is conditional on the choice of a single fixed-weight family and on the pole-stripping convention in Section~\ref{sec:dozz}. The subscript $\mathrm{red}$ emphasizes that this is a reduced family contribution. Restoring the exact factor $\mathscr P_b/(\pi\epsilon_b)$ in \eqref{eq:Rbdef} and the external/current normalizations gives the corresponding DOZZ-dressed three-point data, but does not by itself establish that this object is a term in the quantum celestial four-point OPE. In particular, the classical STZ expression contains a separate shadow block with coefficient $C_{\widetilde\Delta}$. Its finite-$b$ continuation is not included here. Nor do we derive a spectral measure, a fusion-kernel transformation, crossing symmetry, or the sewing of the current sector. These are dynamical questions about the completion of the full correlator, not consequences of the fixed-weight block calculation.

The calculation therefore establishes a consistent reduced continuation of one STZ conformal family beyond $b=0$. It does not 
show that the full Liouville spectrum factorizes into this family, or that the two-term STZ decomposition remains complete at 
finite central charge. The point of the result is more limited: if the selected family is retained as a meaningful component of 
the finite-$b$ celestial scalar sector, then its first correction has the form \eqref{eq:mainresult}, with a separately 
identifiable pole-stripped vertex contribution and a universal Virasoro descendant contribution.

\subsection{Cross-channel singularity on a symmetric MHV slice}
\label{subsec:crosschannel}
We denote by $\delta_{b^2}\mathfrak B_{\sigma,\mathrm{red}}^{(b)}$
the complete term proportional to $b^2$ in \eqref{eq:mainresult},
including both the pole-stripped coefficient response and the Virasoro
contribution. A useful analytic check is available on the symmetric MHV
slice
\begin{equation}
 \nu_1=\nu_2=\nu,\qquad \nu_3=\nu_4=-\nu,
 \qquad \sigma=-\mathrm{i}\nu.
 \label{eq:symmetricMHV}
\end{equation}
On this slice the external holomorphic weights occur in equal pairs,
\begin{equation}
 s_1=s_2=:s_A=\frac{1-\sigma}{2},
 \qquad
 s_3=s_4=:s_B=\frac{\sigma}{2},
 \label{eq:symmetricPairs}
\end{equation}
so that $s_{12}=s_{34}=0$ and
\begin{equation}
 \Vcal_\sigma^{(0)}(x)={}_2F_1(\sigma,\sigma;2\sigma;x).
 \label{eq:symmetricGlobal}
\end{equation}
For equal external pairs, the order-$1/c$ block can also be written in the form derived by Bombini, Giusto and Russo \cite{BGR}:
\begin{equation}
 \Vcal_\sigma^{[1]}(x)
 =12\left[s_As_B f_a(\sigma;x)
 +(s_A+s_B)f_b(\sigma;x)+f_c(\sigma;x)\right].
 \label{eq:BGRdecomp}
\end{equation}
Here the normalization is that of \eqref{eq:blockexp}, namely the factor $1/c$ is not included in $\Vcal_\sigma^{[1]}$. The near-$x=1$ analysis of Ref.~\cite{BGR} shows that the unsuppressed $\log^2(1-x)$ term comes from $f_a$:
\begin{equation}
 f_a(\sigma;x)
 =\frac{\Gamma(2\sigma)}{\Gamma(\sigma)^2}
 \log^2(1-x)+o\!\left(\log^2(1-x)\right),
 \label{eq:faCross}
\end{equation}
whereas the $\log^2$ terms in $f_b$ and $f_c$ are suppressed by one and two powers of $1-x$, respectively. Substituting \eqref{eq:symmetricPairs} gives
\begin{equation}
 \boxed{
 \Vcal_\sigma^{[1]}(x)
 =3\sigma(1-\sigma)\frac{\Gamma(2\sigma)}{\Gamma(\sigma)^2}
 \log^2(1-x)
 +o\!\left(\log^2(1-x)\right).
 }
 \label{eq:V1Cross}
\end{equation}
Here and below, $\delta_{b^2}\Vcal_\sigma$ denotes the term linear in $b^2$ in the fixed-weight expansion, namely
\begin{equation}
 \delta_{b^2}\Vcal_\sigma(x;c_{\mathrm L})
 :=\frac{b^2}{6}\Vcal_\sigma^{[1]}(x).
 \label{eq:delta-b2-block}
\end{equation}
Consequently, the leading logarithm in the finite-$b$ holomorphic block is
\begin{equation}
 \left.\delta_{b^2}\Vcal_\sigma(x;c_{\mathrm L})\right|_{\log^2}
 =\frac{b^2}{2}\sigma(1-\sigma)
 \frac{\Gamma(2\sigma)}{\Gamma(\sigma)^2}
 \log^2(1-x).
 \label{eq:VbCross}
\end{equation}
This coefficient is independent of the pole-stripping response $\kappa_\Delta$: it is fixed by the Virasoro descendant sector. Since
\begin{equation}
 \Vcal_\sigma^{(0)}(x)
 =-\frac{\Gamma(2\sigma)}{\Gamma(\sigma)^2}
 \log(1-x)+O(1),
 \label{eq:V0Cross}
\end{equation}
the combined holomorphic--antiholomorphic family on the real diagonal $x=\bar x\to1^-$ has the leading order-$b^2$ behaviour
\begin{equation}\boxed{
 \delta_{b^2}\mathfrak B_{\sigma,\mathrm{red}}^{(b)}(x,x)
 =-b^2C_\Delta\sigma(1-\sigma)
 \left[\frac{\Gamma(2\sigma)}{\Gamma(\sigma)^2}\right]^2
 \log^3(1-x)
 +O\!\left(b^2\log^2(1-x)\right).
 \label{eq:familyLog3}}
\end{equation}
The limit $x\to1^-$ is taken after extracting the
coefficient at order $b^2$ at fixed $x$. The resulting
asymptotic expansion is therefore not claimed to be
uniform arbitrarily close to the crossed-channel
singularity at finite $b$.

The $\log^2(1-x)$ singularity of an individual order-$1/c$ Virasoro block is known; it is not a new result of the present work. Its role here is as a nontrivial check of the all-level continuation on a kinematic slice where the external weights form equal pairs. As emphasized in Ref.~\cite{BGR}, such enhanced logarithms need not be present in a complete crossed-channel correlator: they can require cancellations after summing over the full set of exchanged conformal families. Equation~\eqref{eq:familyLog3} therefore characterizes the selected family only and gives no claim about the singularity of the completed celestial correlator. The formulas are understood for generic $\sigma$ and by meromorphic continuation where appropriate.

\subsection{Angular dependence and the scope of the result}
The logarithm in \eqref{eq:familyLog3} depends on the conformal cross ratio. For the celestial four-point kinematics, this ratio is determined by the angular separations of the external null directions. In particular, with $x=z_{12}z_{34}/(z_{13}z_{24})$,
\begin{equation}
 |1-x|^2=
 \frac{|2p_1\!\cdot p_4|\,|2p_2\!\cdot p_3|}
 {|2p_1\!\cdot p_3|\,|2p_2\!\cdot p_4|},
 \label{eq:crossratioInvariants}
\end{equation}
up to the usual prescription for incoming and outgoing momenta. Thus the cross-channel logarithm records angular information. We do not identify it with a logarithm in a complete momentum-space amplitude. Such an identification would require the inverse Mellin transform of the fully sewn celestial correlator, including both conformal families, the remaining spectral contribution and the current sector. The logarithm derived here characterizes only the selected family.

\subsection{Relation to the quantum Liouville spectral representation}

The distinction between the reduced construction above and a genuine term in the quantum Liouville four-point function can be stated precisely. In the normalizable Liouville theory, the $s$-channel four-point function is sewn over the continuous spectrum \cite{DornOtto,ZamZam,Teschner,HMW}. We parametrize this spectrum by a real variable $P\geq0$ and set
\begin{equation}
 \alpha(P):=\frac Q2+iP,
 \qquad
 h(P)=\bar h(P)=\frac{Q^2}{4}+P^2.
 \label{eq:LiouvilleSpectrum}
\end{equation}
The sewing representation then reads
\begin{equation}
\begin{aligned}
\left\langle V_{\alpha_1}(\infty)V_{\alpha_2}(1)
V_{\alpha_3}(x,\bar x)V_{\alpha_4}(0)\right\rangle
&=\int_0^\infty\frac{dP}{2\pi}\,
C\bigl(\alpha_1,\alpha_2,\alpha(P)\bigr)\\
&\qquad\times C\bigl(Q-\alpha(P),\alpha_3,\alpha_4\bigr)
\mathcal F_{c,\alpha(P)}(x)
\overline{\mathcal F}_{c,\alpha(P)}(\bar x).
\end{aligned}
\label{eq:Liouville4ptSewing}
\end{equation}
For light external momenta this expression is understood by meromorphic continuation; the physical Hilbert space itself remains the continuous direct integral specified by \eqref{eq:LiouvilleSpectrum} \cite{Teschner}. In this continuation, the antiholomorphic block is analytically continued with the same external and internal momentum labels; the bar does not prescribe complex conjugation of the continued Mellin parameters.

The companion analysis \cite{Companion} carries out a contour continuation on the resonance-preserving trajectory. It identifies two pinching pole orbits whose limiting representatives are $\alpha=b\sigma$ and $\alpha=b(1-\sigma)$, and computes the corresponding simple-pole contribution. The associated Virasoro weights are $h_\sigma=\sigma+b^2\sigma(1-\sigma)$ and $h_{1-\sigma}=1-\sigma+b^2\sigma(1-\sigma)$. This is an on-divisor statement about the singular part of the continued spectral correlator; the deformed contour and other, generically regular, discrete contributions remain part of the full continued answer.

By contrast, the internal momentum used in the present fixed-weight family is
\begin{equation}
 \alpha_\sigma^{\mathrm{fw}}=b\rho_b(\sigma),
 \qquad h(\alpha_\sigma^{\mathrm{fw}})=\sigma.
 \label{eq:lightInternalMomentum}
\end{equation}
For fixed $\sigma$, this weight remains finite as $b\to0$, whereas the lower edge of the normalizable Liouville spectrum behaves as
\begin{equation}
 \frac{Q^2}{4}=\frac{1}{4b^2}+\frac12+\frac{b^2}{4}.
 \label{eq:spectrumGap}
\end{equation}
Thus the selected light representation is not a normalizable intermediate state of the standard Liouville Hilbert space. More importantly, its momentum $\alpha_\sigma^{\mathrm{fw}}=b\rho_b(\sigma)$ is not the pole representative $b\sigma$ obtained on the resonance-preserving trajectory in Ref.~\cite{Companion}. The latter has the $b$-dependent weight $h_\sigma=\sigma+b^2\sigma(1-\sigma)$, whereas the fixed-weight prescription is defined by $h(\alpha_\sigma^{\mathrm{fw}})=\sigma$. The contour-pinch result of the companion paper therefore does not identify the present fixed-weight family with a discrete residue of the exact spectral integral.

The second DOZZ vertex in \eqref{eq:Liouville4ptSewing}, the two-point normalization/reflection factor and the contour prescription are not encoded in $\mathscr R_\Delta(b)$. The exact resonance-preserving sewing calculation in Ref.~\cite{Companion} supplies these ingredients for the singular on-divisor contribution, but it does not determine the off-resonance derivative represented by $\kappa_\Delta$. Likewise, the finite-$b$ shadow family on the resonance divisor is not obtained in the present paper by simply replacing $\sigma$ with $1-\sigma$: Liouville reflection acts on the momentum as $\alpha\mapsto Q-\alpha$, and the relation between the fixed-weight trajectory and the resonance-preserving shadow block is different.

This identifies the precise conditional content of the present result. We construct a scheme-fixed, fixed-weight continuation of the reduced coefficient and the Virasoro descendants of one light family. We do not derive that off-resonance family as a discrete term in the exact Liouville spectral integral. It is a conditional continuation of a selected STZ contribution, distinct from the on-resonance two-family residue derived in the companion analysis.

\section{Conclusions}
\label{sec:conclusions}
We have studied a fixed-weight continuation of one light conformal family in the four-point celestial Liouville construction of STZ. The motivation for keeping the external weights fixed comes from their role as labels of the celestial operators. The condition $\sum_i s_i=1$, by contrast, belongs to the one-screening STZ construction. It specifies the classical starting point, but the inverse Liouville map that preserves the external weights moves the deformed parameters away from the screening divisor at order $b^2$.

The exact DOZZ rearrangement gives a reduced coefficient whose fixed-weight expansion contains the trajectory-response term $\kappa_\Delta$. The exact resonant value of the pole-stripped reduced coefficient, $\left.\mathscr R_b\right|_{\epsilon=0}$, remains equal to $C_\Delta$ in the chosen normalization. The difference between these two coefficients is therefore a response to the path through the DOZZ parameter space, not a new invariant correction to the on-resonance residue. We have kept the full DOZZ prefactor separate and stated explicitly which normalization fixes $\kappa_\Delta$.

Our second result concerns the Virasoro block. By comparing the fixed-weight expansion with the exact screening block on the resonance-preserving path, we obtained the all-level identity \eqref{eq:all-level-hypergeom-identity}. It gives a closed expression \eqref{eq:V1-closed-form} for the first $1/c_{\mathrm L}$ descendant correction in terms of derivatives of the global hypergeometric block and a logarithm of the cross ratio. The comparison with Perlmutter's recursion agrees through levels two, three and four. The descendant contribution is common to the two trajectories. Their difference at this order comes from the change of the global block when its weights vary.

The fixed-weight family remains a conditional continuation of one selected STZ contribution. We do not derive it as a discrete residue of the exact quantum Liouville spectral integral, and we do not construct its finite-$b$ shadow completion. Nor do we obtain the full celestial four-point amplitude, its crossing relations or its current sector. The cross-ratio logarithms should therefore be read as properties of the selected conformal family, not as predictions for the complete scattering amplitude.

The companion analysis answers the complementary question: it derives the two-family singular contribution on the exact one-screening divisor from the pinching of DOZZ poles and the corresponding screening periods. The present paper studies what happens when the external celestial weights are held fixed and the resonance is left. Taken together, the two analyses distinguish the quantum residue on the divisor from the continuation transverse to it. A complete celestial correlator requires the further sewing of the spectral remainder and the current sector, which we leave for future work.

\appendix
\numberwithin{equation}{section}

\section{Near-resonant \texorpdfstring{small-$b$}{small-b} expansion of the pole-stripped
DOZZ coefficient}
\label{app:fixedweightDOZZ}

In this appendix we derive the small-$b$ expansion of the
pole-stripped DOZZ coefficient along the fixed-weight
trajectory. The main subtlety is that the resonance
parameter $\epsilon_b$ tends to zero together with $b$.
Consequently, the fixed-argument asymptotics of
$\Upsilon_b(bu)$ cannot be applied directly to the factor
$\Upsilon_b(b\epsilon_b)$. We first use an exact shift
identity to replace this factor by one with an argument
approaching unity. The resulting expression can then be
expanded using the standard small-$b$ asymptotics.

\subsection{The fixed-weight trajectory and its displacement
from resonance}

The conformal weight associated with the Liouville
momentum $\rho$ is
\begin{equation}
 h_b(\rho)=\rho+b^2\rho(1-\rho).
\end{equation}
Keeping the weight equal to a prescribed value $s$
therefore amounts to solving
\begin{equation}
 s=\rho_b(s)+b^2\rho_b(s)\bigl(1-\rho_b(s)\bigr).
\end{equation}
Expanding this equation around $b=0$ gives
\begin{equation}
 \rho_b(s)
 =s-b^2s(1-s)+\order{b^4}.
 \label{app:rho-fixed-weight}
\end{equation}
For the selected STZ vertex we take
$s_3=\sigma$, with
\begin{equation}
 s_1+s_2+s_3=1.
\end{equation}
Introducing
\begin{equation}
 u_i:=s_i(1-s_i),
 \qquad
 U:=\sum_{i=1}^3u_i,
\end{equation}
we obtain
\begin{align}
 \epsilon_b
 &:=\sum_{i=1}^3\rho_b(s_i)-1
 \nonumber\\
 &=-b^2\sum_{i=1}^3s_i(1-s_i)+\order{b^4}.
\end{align}
Thus,
\begin{equation}
 \boxed{
 \epsilon_b=-b^2U+\order{b^4}.
 }
 \label{app:epsilon-fixed-weight}
\end{equation}
In particular, the fixed-weight trajectory leaves the
three-point screening divisor at order $b^2$, even though
it approaches that divisor as $b\to0$. For the MHV
configuration considered in the main text, the explicit
expression for $U$ is given in \eqref{eq:Uexplicit}.

\subsection{Exact treatment of the near-resonant factor}

We start from the definition of the pole-stripped
coefficient,
\begin{equation}
 \mathscr R_b(\boldsymbol\rho_b)
 =
 \pi\epsilon_b b^2
 \frac{
 \Upsilon_b'(0)
 \prod_{i=1}^3\Upsilon_b(2b\rho_i)
 }{
 \Upsilon_b(b\epsilon_b)
 \prod_{j=1}^3\Upsilon_b(br_j)
 },
 \label{app:Rb-start}
\end{equation}
where $\rho_i=\rho_b(s_i)$ and the quantities $r_j$
are defined in \eqref{eq:epsr}.

The asymptotic expansion of $\Upsilon_b(bu)$ used below
is valid for fixed generic $u$. It cannot be applied
directly to $\Upsilon_b(b\epsilon_b)$ because
$\epsilon_b\to0$. We therefore use the exact shift
identity
\begin{equation}
 \Upsilon_b(x+b)
 =
 \gamma(bx)b^{1-2bx}\Upsilon_b(x),
 \qquad
 \gamma(x)=\frac{\Gamma(x)}{\Gamma(1-x)}.
\end{equation}
Setting $x=b\epsilon_b$ gives
\begin{equation}
 \Upsilon_b\bigl(b(1+\epsilon_b)\bigr)
 =
 \gamma(b^2\epsilon_b)
 b^{1-2b^2\epsilon_b}
 \Upsilon_b(b\epsilon_b).
 \label{app:shift-near-resonance}
\end{equation}
Equivalently,
\begin{equation}
 \frac{1}{\Upsilon_b(b\epsilon_b)}
 =
 \frac{
 \gamma(b^2\epsilon_b)b^{1-2b^2\epsilon_b}
 }{
 \Upsilon_b\bigl(b(1+\epsilon_b)\bigr)
 }.
\end{equation}

Substituting this identity into \eqref{app:Rb-start}
we obtain
\begin{align}
 \mathscr R_b(\boldsymbol\rho_b)
 ={}&
 \pi b\,
 \bigl[b^2\epsilon_b
 \gamma(b^2\epsilon_b)\bigr]
 b^{-2b^2\epsilon_b}
 \nonumber\\
 &\times
 \frac{
 \Upsilon_b'(0)
 \prod_{i=1}^3\Upsilon_b(2b\rho_i)
 }{
 \Upsilon_b\bigl(b(1+\epsilon_b)\bigr)
 \prod_{j=1}^3\Upsilon_b(br_j)
 }.
 \label{app:Rb-shifted}
\end{align}

The argument $1+\epsilon_b$ now tends to unity and
therefore remains in a regular neighbourhood of the
Gamma-function arguments appearing in the asymptotic
expansion. The remaining factor involving $\gamma$ is
also regular after multiplication by $b^2\epsilon_b$.
Indeed, for small $z$,
\begin{equation}
 \gamma(z)=\frac{1}{z}-2\gamma_E+\order{z},
\end{equation}
and hence
\begin{equation}
 z\gamma(z)
 =
 1-2\gamma_Ez+\order{z^2}
 =
 \exp\left[-2\gamma_Ez+\order{z^2}\right].
 \label{app:gamma-regular}
\end{equation}
In particular,
\begin{equation}
 b^2\epsilon_b\gamma(b^2\epsilon_b)
 =
 \exp\left[
 -2\gamma_Eb^2\epsilon_b
 +\order{b^4\epsilon_b^2}
 \right].
 \label{app:gamma-epsilon}
\end{equation}

\subsection{Application of the \texorpdfstring{small-$b$}{small-b} asymptotics}

For fixed generic $u$ in a compact set avoiding the
poles of the Gamma factors, we use the small-$b$
asymptotic expansion
\cite{Thorn,OurDOZZ},
\begin{equation}
 \Upsilon_b(bu)
 \sim
 b\Upsilon_b'(0)
 \frac{b^{b^2u(1-u)-u}}{\Gamma(u)}
 \exp\left[
 \gamma_Eb^2u(1-u)+\order{b^6}
 \right].
 \label{app:Upsilon-asymptotics}
\end{equation}
Along the fixed-weight trajectory, all the arguments
to which this formula is applied remain in regular
compact neighbourhoods for generic external weights.
These arguments are
\begin{equation}
 2\rho_1,\quad 2\rho_2,\quad 2\rho_3,
 \qquad
 r_1,\quad r_2,\quad r_3,\quad 1+\epsilon_b.
\end{equation}
Thus the asymptotic expansion can be used uniformly
along the trajectory.

To keep track of the powers of $b$, let
\begin{equation}
 S:=\rho_1+\rho_2+\rho_3=1+\epsilon_b.
\end{equation}
The definitions of $r_j$ imply
\begin{equation}
 r_1+r_2+r_3=S.
\end{equation}
Consequently,
\begin{equation}
 \sum_{i=1}^3 2\rho_i
 =
 \sum_{j=1}^3r_j+(1+\epsilon_b).
 \label{app:linear-sum}
\end{equation}
The corresponding quadratic combination satisfies
\begin{equation}
 \begin{aligned}
 \sum_{i=1}^3(2\rho_i)(1-2\rho_i)
 ={}&
 \sum_{j=1}^3r_j(1-r_j)
 \\
 &+(1+\epsilon_b)
 \bigl[1-(1+\epsilon_b)\bigr].
 \end{aligned}
 \label{app:quadratic-sum}
\end{equation}
For completeness, this identity follows from
\begin{equation}
 \sum_{j=1}^3r_j^2
 =
 4\sum_{i=1}^3\rho_i^2-S^2.
\end{equation}
Equations \eqref{app:linear-sum} and
\eqref{app:quadratic-sum} show that both the linear
powers of $b$ and the terms proportional to
$b^2u(1-u)$ in the exponents of
\eqref{app:Upsilon-asymptotics} cancel between the
numerator and denominator of the ratio in
\eqref{app:Rb-shifted}.

The factors of $\Upsilon_b'(0)$ cancel as well:
there are four such factors in the numerator, including
the explicit one, and four in the denominator. The
three numerator functions contribute three explicit
powers of $b$, whereas the four denominator functions
contribute four. The resulting ratio is therefore
\begin{equation}
 \begin{aligned}
 &\frac{
 \Upsilon_b'(0)
 \prod_{i=1}^3\Upsilon_b(2b\rho_i)
 }{
 \Upsilon_b\bigl(b(1+\epsilon_b)\bigr)
 \prod_{j=1}^3\Upsilon_b(br_j)
 }
 \\
 &\qquad =
 \frac{1}{b}\,
 \frac{
 \Gamma(r_1)\Gamma(r_2)\Gamma(r_3)
 \Gamma(1+\epsilon_b)
 }{
 \prod_{i=1}^3\Gamma(2\rho_i)
 }
 \exp\left[\order{b^6}\right].
 \end{aligned}
 \label{app:Upsilon-ratio}
\end{equation}
Using the function
\begin{equation}
 H(\boldsymbol\rho)
 :=
 \frac{
 \Gamma(r_1)\Gamma(r_2)\Gamma(r_3)
 }{
 \Gamma(2\rho_1)\Gamma(2\rho_2)\Gamma(2\rho_3)
 },
 \label{app:H-definition}
\end{equation}
we can write this result as
\begin{equation}
 \frac{
 \Upsilon_b'(0)
 \prod_{i=1}^3\Upsilon_b(2b\rho_i)
 }{
 \Upsilon_b\bigl(b(1+\epsilon_b)\bigr)
 \prod_{j=1}^3\Upsilon_b(br_j)
 }
 =
 \frac{1}{b}\,
 \Gamma(1+\epsilon_b)H(\boldsymbol\rho_b)
 \exp\left[\order{b^6}\right].
 \label{app:Upsilon-ratio-H}
\end{equation}

Substituting \eqref{app:Upsilon-ratio-H} into
\eqref{app:Rb-shifted}, and using
\eqref{app:gamma-epsilon}, we obtain
\begin{equation}
 \boxed{
 \mathscr R_b(\boldsymbol\rho_b)
 =
 \pi\Gamma(1+\epsilon_b)H(\boldsymbol\rho_b)
 \exp\left[
 -2b^2\epsilon_b(\log b+\gamma_E)
 +\order{b^6}
 \right].
 }
 \label{app:Rb-intermediate}
\end{equation}
Here we have used
$\epsilon_b=\order{b^2}$, so that the remainder
$\order{b^4\epsilon_b^2}$ from
\eqref{app:gamma-epsilon} is of higher order and is
included in $\order{b^6}$.

\subsection{The fixed-weight correction}

We now expand the factors in
\eqref{app:Rb-intermediate} along the trajectory.
From \eqref{app:epsilon-fixed-weight},
\begin{equation}
 \epsilon_b=-b^2U+\order{b^4},
\end{equation}
and therefore
\begin{equation}
 -2b^2\epsilon_b(\log b+\gamma_E)
 =
 \order{b^4\log b}.
\end{equation}
The exponential in \eqref{app:Rb-intermediate} consequently
contributes only at order $b^4\log b$:
\begin{equation}
 \exp\left[
 -2b^2\epsilon_b(\log b+\gamma_E)
 +\order{b^6}
 \right]
 =
 1+\order{b^4\log b}.
 \label{app:exponential-order}
\end{equation}

The Gamma function gives
\begin{equation}
 \begin{aligned}
 \Gamma(1+\epsilon_b)
 &=
 1-\gamma_E\epsilon_b+\order{\epsilon_b^2}
 \\
 &=
 1+\gamma_Eb^2U+\order{b^4}.
 \end{aligned}
 \label{app:Gamma-expansion}
\end{equation}
On the other hand, using
\begin{equation}
 \rho_b(s_i)=s_i-b^2u_i+\order{b^4},
 \qquad
 u_i=s_i(1-s_i),
\end{equation}
we find
\begin{equation}
 \begin{aligned}
 H(\boldsymbol\rho_b)
 =
 H(\boldsymbol s)\Bigg[
 1-b^2\sum_{i=1}^3u_i
 \left.
 \frac{\partial}{\partial\rho_i}
 \log H(\boldsymbol\rho)
 \right|_{\boldsymbol\rho=\boldsymbol s}
 +\order{b^4}
 \Bigg].
 \end{aligned}
 \label{app:H-expansion}
\end{equation}

Combining \eqref{app:exponential-order},
\eqref{app:Gamma-expansion}, and
\eqref{app:H-expansion}, we obtain
\begin{equation}
 \begin{aligned}
 \mathscr R_b(\boldsymbol\rho_b)
 ={}&
 \pi H(\boldsymbol s)
 \Bigg[
 1+b^2\Bigg(
 \gamma_EU
 \\
 &\quad
 -\sum_{i=1}^3u_i
 \left.
 \frac{\partial}{\partial\rho_i}
 \log H(\boldsymbol\rho)
 \right|_{\boldsymbol\rho=\boldsymbol s}
 \Bigg)
 +\order{b^4\log b}
 \Bigg].
 \end{aligned}
 \label{app:Rb-expanded}
\end{equation}
Since $\pi H(\boldsymbol s)=C_\Delta$, the coefficient
of the first finite-$b$ correction is
\begin{equation}
 \boxed{
 \kappa_\Delta
 =
 \gamma_EU
 -
 \left.
 \sum_{i=1}^3s_i(1-s_i)
 \frac{\partial}{\partial\rho_i}
 \log H(\boldsymbol\rho)
 \right|_{\boldsymbol\rho=\boldsymbol s}.
 }
 \label{app:kappa-derivative}
\end{equation}
This establishes the result quoted in
\eqref{eq:Rbfinal}.

For an explicit representation, introduce the digamma
function $\psi(z)=\Gamma'(z)/\Gamma(z)$. From
\eqref{app:H-definition} and the definitions of $r_j$,
we obtain
\begin{align}
 \frac{\partial}{\partial\rho_1}\log H
 &=
 \psi(r_1)-\psi(r_2)+\psi(r_3)
 -2\psi(2\rho_1),
 \nonumber\\
 \frac{\partial}{\partial\rho_2}\log H
 &=
 \psi(r_1)+\psi(r_2)-\psi(r_3)
 -2\psi(2\rho_2),
 \nonumber\\
 \frac{\partial}{\partial\rho_3}\log H
 &=
 -\psi(r_1)+\psi(r_2)+\psi(r_3)
 -2\psi(2\rho_3).
 \label{app:H-log-derivatives}
\end{align}
On the resonance surface
$s_1+s_2+s_3=1$, with $s_3=\sigma$, these
combinations become
\begin{equation}
 r_1=1-2s_3,\qquad
 r_2=1-2s_1,\qquad
 r_3=1-2s_2.
 \label{app:r-resonance}
\end{equation}
Consequently, the fixed-weight correction
\eqref{app:kappa-derivative} can be expressed entirely
in terms of digamma functions as
\begin{align}
 \kappa_\Delta={}&\gamma_E U
 \nonumber\\
 &-u_1\bigl[
 \psi(1-2s_3)-\psi(1-2s_1)
 +\psi(1-2s_2)-2\psi(2s_1)
 \bigr]
 \nonumber\\
 &-u_2\bigl[
 \psi(1-2s_3)+\psi(1-2s_1)
 -\psi(1-2s_2)-2\psi(2s_2)
 \bigr]
 \nonumber\\
 &-u_3\bigl[
 -\psi(1-2s_3)+\psi(1-2s_1)
 +\psi(1-2s_2)-2\psi(2s_3)
 \bigr],
 \label{app:kappa-digamma}
\end{align}
where $u_i=s_i(1-s_i)$ and
$U=u_1+u_2+u_3$.

\section{Details of the large-\texorpdfstring{$c$}{c} Virasoro expansion}
\label{app:virasoro-details}

\subsection{Iteration of the \texorpdfstring{$c$}{c}-recursion}
\label{app:c-recursion-iteration}

We recall the form of the $c$-recursion used in the main text. Let
$\mathcal F(c;\boldsymbol h,h_p;x)$ denote the standard $s$-channel
Virasoro block, including its leading factor $x^{h_p}$. In Perlmutter's
conventions it obeys \cite{Perlmutter,ZamolodchikovC}
\begin{equation}
\begin{aligned}
 \mathcal F(c;\boldsymbol h,h_p;x)
 ={}&x^{h_p}{}_2F_1\!\left(
 h_p+h_{12},h_p+h_{34};2h_p;x
 \right)
 \\
 &+\sum_{\substack{m\geq1,\,n\geq2}}
 \frac{R_{mn}(\boldsymbol h,h_p)}
 {c-c_{mn}(h_p)}
 \mathcal F\bigl(c_{mn}(h_p);
 \boldsymbol h,h_p+mn;x\bigr).
\end{aligned}
\label{eq:app-c-recursion}
\end{equation}
The degenerate central charges are
\begin{equation}
 c_{mn}(h_p)=13-6\left(t_{mn}(h_p)+t_{mn}(h_p)^{-1}\right),
 \label{eq:app-cmn}
\end{equation}
where
\begin{equation}
 t_{mn}(h_p)=
 \frac{2h_p+mn-1+
 \sqrt{4h_p(h_p+mn-1)+(m-n)^2}}
 {n^2-1}.
 \label{eq:app-tmn}
\end{equation}
We use the positive square-root branch in the standard 
parameterization and analytically continue this branch when the weights
are complex. For completeness, we record the residue
normalization. It is the one used in Ref.~\cite{Perlmutter} (see also~\cite{HJP}):
\begin{equation}
 R_{mn}(\boldsymbol h,h_p)
 =A_{mn}(h_p)P_{mn}(\boldsymbol h,h_p).
 \label{eq:app-R-factorization}
\end{equation}
Introduce
\begin{equation}
 \ell_{jk}:=\frac{j-k t_{mn}}{\sqrt{t_{mn}}},
 \qquad
 \ell_i:=\sqrt{h_i+\frac{\ell_{11}^2}{4}},
 \quad i=1,2,3,4,
 \label{eq:app-ell-definitions}
\end{equation}
where the dependence of these quantities on $(m,n,h_p)$ is understood.
Then
\begin{align}
 P_{mn}(\boldsymbol h,h_p)
 ={}&\prod_{j,k}
 \left(\ell_2+\ell_1-\frac{\ell_{jk}}{2}\right)
 \left(\ell_2-\ell_1-\frac{\ell_{jk}}{2}\right)
 \nonumber\\
 &\times
 \left(\ell_3+\ell_4-\frac{\ell_{jk}}{2}\right)
 \left(\ell_3-\ell_4-\frac{\ell_{jk}}{2}\right),
 \label{eq:app-Pmn}
\end{align}
and
\begin{equation}
 A_{mn}(h_p)
 =-\frac12
 \left[
 \frac{24(t_{mn}^{-1}-t_{mn})}
 {(m^2-1)t_{mn}^{-1}-(n^2-1)t_{mn}}
 \right]
 \prod_{a,b}\frac{1}{\ell_{ab}}.
 \label{eq:app-Amn}
\end{equation}
The product ranges are
\begin{align}
 j&=-m+1,-m+3,\ldots,m-1,
 &k&=-n+1,-n+3,\ldots,n-1,
 \nonumber\\
 a&=-m+1,-m+2,\ldots,m,
 &b&=-n+1,-n+2,\ldots,n,
 \label{eq:app-residue-ranges}
\end{align}
with the pairs $(a,b)=(0,0)$ and $(m,n)$ omitted from the last product.
No change of residue normalization is made here. It is convenient to write
\begin{equation}
 \gamma_{mn}(c;\boldsymbol h,h_p)
 :=\frac{R_{mn}(\boldsymbol h,h_p)}
 {c-c_{mn}(h_p)}.
 \label{eq:app-gamma-mn}
\end{equation}
Then \eqref{eq:app-c-recursion} is a sum of shifted Virasoro blocks with
coefficients $\gamma_{mn}$.

For an iterated chain of $j$ recursion steps, define
\begin{equation}
 p_\ell:=\sigma+\Delta h^{(\ell-1)},
 \qquad
 \Delta h^{(\ell)}:=\sum_{r=1}^{\ell}m_rn_r,
 \qquad \Delta h^{(0)}=0.
 \label{eq:app-chain-p}
\end{equation}
At the first step the central charge is the original $c$. After the first
step it is fixed to the corresponding degenerate value. Thus the effective
central charges are
\begin{equation}
 c_{\mathrm{eff}}^{(1)}=c,
 \qquad
 c_{\mathrm{eff}}^{(\ell)}
 =c_{m_{\ell-1}n_{\ell-1}}(p_{\ell-1}),
 \quad \ell\geq2.
 \label{eq:app-effective-c}
\end{equation}
The contribution of a specified chain to the coefficient $\chi_q(c)$ is
therefore
\begin{equation}
 \left.
 \prod_{\ell=1}^{j}
 \gamma_{m_\ell n_\ell}
 \bigl(c_{\mathrm{eff}}^{(\ell)};
 \boldsymbol h,p_\ell\bigr)
 \right|_{\sum_{\ell=1}^{j}m_\ell n_\ell=q}.
 \label{eq:app-chain-product}
\end{equation}
Summing over all admissible chains gives the global-decomposition
coefficient. The restriction $n_\ell\geq2$ implies
$m_\ell n_\ell\geq2$, and hence the maximal number of steps at total level
$q$ is $\lfloor q/2\rfloor$.

We now take the large-$c$ limit. Only the first factor in
\eqref{eq:app-chain-product} depends on the original central charge:
\begin{equation}
 c\,\gamma_{m_1n_1}(c;\boldsymbol h,\sigma)
 =\frac{c\,R_{m_1n_1}(\boldsymbol h,\sigma)}
 {c-c_{m_1n_1}(\sigma)}
 \longrightarrow R_{m_1n_1}(\boldsymbol h,\sigma).
 \label{eq:app-first-chain-limit}
\end{equation}
Every later factor is evaluated at a finite degenerate central charge and
therefore remains finite for generic weights. Consequently,
\begin{equation}
\begin{aligned}
 \lim_{c\to\infty}c\,\chi_q(c;\boldsymbol h,\sigma)
 ={}&
 \sum_{j=1}^{\lfloor q/2\rfloor}
 \sum_{\substack{m_\ell\geq1,\ n_\ell\geq2\\
                  \sum_{\ell=1}^{j}m_\ell n_\ell=q}}
 R_{m_1n_1}(\boldsymbol h,\sigma)
 \\
 &\times\prod_{\ell=2}^{j}
 \frac{
 R_{m_\ell n_\ell}(\boldsymbol h,p_\ell)
 }{
 c_{m_{\ell-1}n_{\ell-1}}(p_{\ell-1})
 -c_{m_\ell n_\ell}(p_\ell)
 }.
\end{aligned}
\label{eq:app-chi-chain-limit}
\end{equation}
This is precisely \eqref{eq:chiAllLevel}. The formula is understood for
generic weights, for which the displayed denominators do not vanish;
exceptional values are reached by meromorphic continuation.

For the first two-step chain, the degenerate charge can also be written
explicitly. From \eqref{eq:app-tmn},
\begin{equation}
 t_{12}(h)=\frac{2(2h+1)}{3},
 \qquad
 c_{12}(h)=9-8h-\frac{9}{2h+1},
 \label{eq:app-c12-explicit}
\end{equation}
so that
\begin{equation}
 c_{12}(\sigma)-c_{12}(\sigma+2)
 =\frac{4(16\sigma^2+48\sigma+11)}
 {(2\sigma+1)(2\sigma+5)}.
 \label{eq:app-c12-difference}
\end{equation}
At the first few levels the allowed chains are easy to list. At $q=2$
there is only the one-step chain $(1,2)$, and at $q=3$ only $(1,3)$.
At $q=4$ the one-step chains are $(1,4)$ and $(2,2)$, while the only
two-step chain is $(1,2)\to(1,2)$. This gives
\begin{align}
 \chi_2^{[1]}&=R_{12},\\
 \chi_3^{[1]}&=R_{13},\\
 \chi_4^{[1]}&=R_{14}+R_{22}
 +\frac{R_{12}(\boldsymbol h,\sigma)
 R_{12}(\boldsymbol h,\sigma+2)}
 {c_{12}(\sigma)-c_{12}(\sigma+2)},
\end{align}
in agreement with \eqref{eq:chiLow}.

\subsection{The level-two quasi-primary and its normalization}
\label{app:level-two}

For a highest-weight state $|h\rangle$, the level-two descendant basis is
$\{L_{-2}|h\rangle,L_{-1}^2|h\rangle\}$. The Virasoro commutation
relations give
\begin{equation}
 G^{(2)}(h)=
 \left(\begin{matrix}
 c/2+4h&6h\\
 6h&4h(2h+1)
 \end{matrix}\right).
 \label{eq:app-Gram2}
\end{equation}
Let
\begin{equation}
 |Q_2\rangle=(L_{-2}-aL_{-1}^2)|h\rangle.
\end{equation}
Orthogonality to the global descendant requires
\begin{equation}
 0=\langle h|L_1^2|Q_2\rangle
 =6h-4a h(2h+1),
\end{equation}
so, for generic $h$,
\begin{equation}
 a=\frac{3}{2(2h+1)}.
\end{equation}
The corresponding norm is
\begin{equation}
 \begin{aligned}
 \langle Q_2|Q_2\rangle
 &=(1,-a)G^{(2)}(h)(1,-a)^{\mathsf T}\\
 &=\frac c2+4h-\frac{9h}{2h+1}
 =\frac c2+\frac{h(8h-5)}{2h+1}.
 \end{aligned}
 \label{eq:app-Q2-norm}
\end{equation}
Setting $h=\sigma$ gives \eqref{eq:Q2} and \eqref{eq:Gram2}.

The Ward identities determine the normalized matrix elements of the two
basis descendants. Denote by $M_{12}$ and $M_{34}$ the normalized three-point
matrix elements in the left and right channels, respectively. For the left
pair, with external weights $s_1$ at infinity and $s_2$ at one, the normalized
three-point function with the internal primary at $z$ is proportional to
$(1-z)^{-p_{12}}$, where $p_{12}=\sigma+s_2-s_1$. Its second derivative
at $z=0$ gives the $L_{-1}^2$ matrix element. The stress-tensor Ward identity,
integrated with the contour kernel for $L_{-2}$, gives
\begin{align}
 M_{12}(L_{-2})&=\sigma+2s_2-s_1,
 \label{eq:app-left-L2}\\
 M_{12}(L_{-1}^2)&=(\sigma+s_2-s_1)(\sigma+s_2-s_1+1).
 \label{eq:app-left-L1sq}
\end{align}
For the right pair, the same Ward-identity calculation with
$p_{34}=\sigma+s_3-s_4$ gives the corresponding matrix elements
\begin{align}
 M_{34}(L_{-2})&=\sigma+2s_3-s_4,
 \\
 M_{34}(L_{-1}^2)&=(\sigma+s_3-s_4)(\sigma+s_3-s_4+1).
\end{align}
Combining each pair with the coefficient $a=3/[2(2\sigma+1)]$ gives
\begin{align}
 \beta_{12}&=\sigma+2s_2-s_1
 -\frac{3(\sigma+s_2-s_1)(\sigma+s_2-s_1+1)}
 {2(2\sigma+1)},\\
 \beta_{34}&=\sigma+2s_3-s_4
 -\frac{3(\sigma+s_3-s_4)(\sigma+s_3-s_4+1)}
 {2(2\sigma+1)}.
\end{align}
Since there is a single level-two quasi-primary, its contribution to the
global decomposition is the product of these two normalized matrix elements
divided by its norm:
\begin{equation}
 \chi_2(c)
 =\frac{\beta_{12}\beta_{34}}
 {c/2+\sigma(8\sigma-5)/(2\sigma+1)}.
 \label{eq:app-chi2-finitec}
\end{equation}
It follows that
\begin{equation}
 \chi_2^{[1]}=\lim_{c\to\infty}c\chi_2(c)
 =2\beta_{12}\beta_{34},
\end{equation}
which proves \eqref{eq:chi2}.

\subsection{Variation of the global block along the resonance-preserving path}
\label{app:global-variation}

For general weights, write the reduced global block as
\begin{equation}
 \begin{aligned}
 \mathcal G_{\mathrm{glob}}
 ={}&x^{\lambda(t)}\\
 &\times{}_2F_1\bigl(A(t),B(t);C(t);x\bigr),
 \end{aligned}
\end{equation}
with
\begin{align}
 \lambda(t)&=h_{\mathrm{int}}(t)-h_3(t)-h_4(t),\\
 A(t)&=h_{\mathrm{int}}(t)+h_3(t)-h_4(t),\\
 B(t)&=h_{\mathrm{int}}(t)+h_2(t)-h_1(t),\\
 C(t)&=2h_{\mathrm{int}}(t).
\end{align}
Along the path \eqref{eq:path-resonant-weights},
\begin{align}
 \dot\lambda(0)&=u_\sigma-u_3-u_4=-2s_3s_4,\\
 \dot A(0)&=u_\sigma+u_3-u_4=2s_3(1-\sigma),\\
 \dot B(0)&=u_\sigma+u_2-u_1=2\sigma s_2,\\
 \dot C(0)&=2u_\sigma=2\sigma(1-\sigma).
\end{align}
The derivative of the leading factor is
\begin{equation}
 \left.\frac{d}{dt}x^{\lambda(t)}\right|_{t=0}
 =-2s_3s_4\log x,
\end{equation}
while the derivative of the hypergeometric factor is
\begin{equation}
 \left.\frac{d}{dt}{}_2F_1(A(t),B(t);C(t);x)\right|_{t=0}
 =\dot A(0)\partial_A\phi_\sigma
 +\dot B(0)\partial_B\phi_\sigma
 +\dot C(0)\partial_C\phi_\sigma.
\end{equation}
Combining these terms proves \eqref{eq:Dwt-explicit}.

To compare the two paths, expand the fixed-weight block as
\begin{equation}
 \mathcal F_\sigma^{\mathrm{FW}}(x)
 =\phi_\sigma(x)+\frac{t}{6}\mathcal V_\sigma^{[1]}(x)+O(t^2).
\end{equation}
For the resonance-preserving path, the same expansion is evaluated at
$h_i(t)$ and $h_{\mathrm{int}}(t)$. The leading global block contributes
its directional derivative $t\mathcal D_{\mathrm{wt}}\phi_\sigma$.
The variation of $\mathcal V^{[1]}$ itself is multiplied by the explicit
factor $t$ and is therefore of order $t^2$. This gives
\begin{equation}
 \mathcal F_\sigma^{\mathrm{RP}}(x)
 =\phi_\sigma(x)+t\left[
 \mathcal D_{\mathrm{wt}}\phi_\sigma(x)
 +\frac16\mathcal V_\sigma^{[1]}(x)
 \right]+O(t^2).
 \label{eq:app-RP-chain-rule}
\end{equation}

The exact block in \eqref{eq:exact-RP-block} is obtained from the
one-screening period. We recall the argument that identifies this period
with a Virasoro block. The dual screening field
$S(w)=V_{1/b}(w)$ has conformal weight
\begin{equation}
 h_{1/b}=\frac{1}{b}\left(Q-\frac{1}{b}\right)=1,
 \qquad Q=b+b^{-1}.
\end{equation}
Its OPE with the stress tensor therefore has the primary-field form
\begin{equation}
 T(z)S(w)\sim
 \frac{S(w)}{(z-w)^2}
 +\frac{\partial_w S(w)}{z-w},
\end{equation}
which is equivalent to
\begin{equation}
 [L_n,S(w)]=\partial_w\bigl(w^{n+1}S(w)\bigr).
 \label{eq:app-screening-commutator}
\end{equation}
For a closed or admissible relative cycle in the local system of the
multivalued screening differential, the integrated screening charge
\begin{equation}
 Q_\Gamma:=\int_\Gamma S(w)\,dw
\end{equation}
therefore satisfies $[L_n,Q_\Gamma]=0$: the commutator is the integral
of a total derivative, whose twisted-cycle boundary vanishes. The Euler
interval used to evaluate the period is a representative of this twisted
homology class, obtained by resolving a Pochhammer contour; the statement
is first established where that representation converges and then extended
by analytic continuation.

In the frame $(\infty,1,x,0)$, the holomorphic screening differential
for the selected $s$-channel period is
\begin{equation}
 \omega(w;x)
 :=w^{-2s_4}(w-x)^{-2s_3}(w-1)^{-2s_2}\,dw.
 \label{eq:app-screening-differential}
\end{equation}
For $0<x<1$, choose the branch obtained by continuation from the
convergence domain and represent the relevant twisted cycle by the interval
$1<w<\infty$. Its period is
\begin{equation}
 I_\sigma(x)
 :=\int_1^\infty
 w^{-2s_4}(w-x)^{-2s_3}(w-1)^{-2s_2}\,dw.
 \label{eq:app-first-period-integral}
\end{equation}
The interval is a convenient representative of the twisted cycle, not an
independent assertion that an unweighted open interval is a closed
screening charge. The commutator argument above applies to the underlying
Pochhammer cycle and hence to this representative by analytic continuation.

Set $t=1/w$. Using $s_1+s_2+s_3+s_4=1$, we obtain
\begin{equation}
 I_\sigma(x)
 =\int_0^1
 t^{-2s_1}(1-t)^{-2s_2}(1-xt)^{-2s_3}\,dt.
 \label{eq:app-first-period-euler}
\end{equation}
In the domain where the Euler integral converges, the identity
\begin{equation}
 \int_0^1 t^{a-1}(1-t)^{c-a-1}(1-xt)^{-d}\,dt
 =B(a,c-a)\,{}_2F_1(a,d;c;x)
 \label{eq:app-euler-hypergeom}
\end{equation}
with $a=1-2s_1$, $c-a=1-2s_2$, $d=2s_3$ and
$c=2-2s_1-2s_2=2\sigma$ gives
\begin{equation}
 I_\sigma(x)
 =B(1-2s_1,1-2s_2)
 {}_2F_1(2s_3,1-2s_1;2\sigma;x).
 \label{eq:app-first-period}
\end{equation}
The result extends meromorphically to generic complex external weights.
Dividing by the beta-function factor gives unit leading OPE coefficient
and the classical block $\phi_\sigma(x)$.

The external-external contractions in the same conformal frame give the
kinematic factor
\begin{equation}
 \mathcal K_b(x,\bar x)
 =x^{-2ts_3s_4}\bar x^{-2ts_3s_4}
 (1-x)^{-2ts_2s_3}(1-\bar x)^{-2ts_2s_3},
 \label{eq:app-screening-kinematic}
\end{equation}
where the antiholomorphic factor uses the same analytically continued
Mellin weights as the holomorphic one. Its holomorphic factor is
$x^{-2ts_3s_4}(1-x)^{-2ts_2s_3}$. Restoring it gives the normalized
period
\begin{equation}
 \mathcal F_\sigma^{\mathrm{RP}}(x)
 =x^{-2ts_3s_4}(1-x)^{-2ts_2s_3}\phi_\sigma(x).
 \label{eq:app-exact-screening-block}
\end{equation}
Its leading power implies
\begin{equation}
 h_{\mathrm{int}}-h_3(t)-h_4(t)=-2ts_3s_4,
 \end{equation}
which, with $h_i(t)=s_i+tu_i$, gives
\begin{equation}
 h_{\mathrm{int}}
 =\sigma+t\bigl(u_3+u_4-2s_3s_4\bigr)
 =\sigma+t\sigma(1-\sigma).
\end{equation}
Thus the period has the correct intermediate weight. Since the integrated
screening charge intertwines the Virasoro representations and the
beta-normalized period has unit leading OPE coefficient, uniqueness of the
normalized block in a generic nondegenerate Verma module identifies it with
the Virasoro block. This establishes the exact finite-$b$ representation
used in the main text; it extends meromorphically away from the generic
parameter domain.

Expanding the two prefactors gives
\begin{equation}
 \begin{aligned}
 \mathcal F_\sigma^{\mathrm{RP}}(x)
 =\phi_\sigma(x)-2t\bigl[
 s_3s_4\log x+s_2s_3\log(1-x)
 \bigr]\phi_\sigma(x)+O(t^2).
 \end{aligned}
 \label{eq:app-RP-expanded}
\end{equation}
Comparing \eqref{eq:app-RP-chain-rule} and
\eqref{eq:app-RP-expanded} proves
\eqref{eq:all-level-weight-identity}. Substituting
\eqref{eq:Dwt-explicit} then proves
\eqref{eq:all-level-hypergeom-identity} and
\eqref{eq:V1-closed-form}. The argument is valid in the OPE disk and
extends by analytic continuation wherever the blocks and the parameter
derivatives are defined.

\subsection{Extraction of the shifted global block coefficients}
\label{app:triangular-checks}

We give the coefficient extraction that relates the Taylor expansion of
the closed form \eqref{eq:V1-closed-form} to the global-decomposition
coefficients in \eqref{eq:V1all}. Set
\begin{equation}
 a_n:=\frac{(A)_n(B)_n}{(C)_n n!},
 \qquad
 S_n(z):=\sum_{k=0}^{n-1}\frac{1}{z+k},
 \quad n\geq1,
 \qquad S_0(z):=0.
 \label{eq:app-an-Sn}
\end{equation}
The parameter derivatives of the hypergeometric coefficients are
\begin{equation}
 \partial_Aa_n=a_nS_n(A),\qquad
 \partial_Ba_n=a_nS_n(B),\qquad
 \partial_Ca_n=-a_nS_n(C).
 \label{eq:app-an-derivatives}
\end{equation}
Moreover,
\begin{equation}
 [x^n]\bigl(\log(1-x)\phi_\sigma(x)\bigr)
 =-\sum_{k=1}^{n}\frac{a_{n-k}}{k}.
 \label{eq:app-log-convolution}
\end{equation}
It follows directly from \eqref{eq:V1-closed-form} that, if
\begin{equation}
 \mathcal V_\sigma^{[1]}(x)=\sum_{n=0}^{\infty}v_nx^n,
\end{equation}
then for $n\geq1$
\begin{equation}
\begin{aligned}
 v_n={}&-6a_n\Bigl[
 2s_3(1-\sigma)S_n(A)
 +2\sigma s_2S_n(B)
 -2\sigma(1-\sigma)S_n(C)
 \Bigr]
 \\
 &+12s_2s_3\sum_{k=1}^{n}\frac{a_{n-k}}{k}.
\end{aligned}
\label{eq:app-vn}
\end{equation}
For $n=1$, this formula gives $v_1=0$, as required by the absence of an
independent level-one quasi-primary.

The first shifted global blocks in \eqref{eq:V1all} have the expansions
\begin{align}
 x^2{}_2F_1(A+2,B+2;C+4;x)
 &=x^2+\frac{(A+2)(B+2)}{C+4}x^3
 \nonumber\\
 &\quad+
 \frac{(A+2)_2(B+2)_2}{2(C+4)_2}x^4+O(x^5),
 \label{eq:app-shifted-q2}\\
 x^3{}_2F_1(A+3,B+3;C+6;x)
 &=x^3+\frac{(A+3)(B+3)}{C+6}x^4+O(x^5),
 \label{eq:app-shifted-q3}\\
 x^4{}_2F_1(A+4,B+4;C+8;x)
 &=x^4+O(x^5).
 \label{eq:app-shifted-q4}
\end{align}
Matching powers of $x$ gives the triangular relations
\begin{align}
 \chi_2^{[1]}&=v_2,\\
 \chi_3^{[1]}&=v_3-
 \chi_2^{[1]}\frac{(A+2)(B+2)}{C+4},\\
 \chi_4^{[1]}&=v_4
 -\chi_2^{[1]}\frac{(A+2)_2(B+2)_2}{2(C+4)_2}
 -\chi_3^{[1]}\frac{(A+3)(B+3)}{C+6}.
 \label{eq:app-triangular}
\end{align}
This explains why the coefficients $\chi_q^{[1]}$ cannot be identified
with the raw Taylor coefficients $v_q$ beyond the first nonzero level.

Finally, impose the MHV relations and write
\begin{equation}
 s_1=\frac{1-\sigma+s_{12}}{2},\qquad
 s_2=\frac{1-\sigma-s_{12}}{2},\qquad
 s_3=\frac{\sigma+s_{34}}{2},\qquad
 s_4=\frac{\sigma-s_{34}}{2}.
 \label{eq:app-MHV-substitution}
\end{equation}
Substitution into \eqref{eq:app-vn} and
\eqref{eq:app-triangular} gives
\begin{equation}
 \begin{aligned}
 \chi_2^{[1]}
 ={}&\frac{3(s_{34}^2-\sigma^2)
 (3s_{12}^2+\sigma^2-1)}
 {2(2\sigma+1)^2}\\
 ={}&2\beta_{12}\beta_{34}.
 \end{aligned}
 \label{eq:app-chi2-explicit}
\end{equation}
and
\begin{equation}
 \chi_3^{[1]}
 =\frac{2s_3s_4s_{12}s_{34}
 (s_{12}^2+\sigma^2+\sigma-1)}
 {\sigma(\sigma+1)^2(\sigma+2)}.
 \label{eq:app-chi3-explicit}
\end{equation}
At level four, the same substitution yields the expression displayed in
\eqref{eq:chi4-recursion-check}. Its decomposition into the two one-step
residues and the two-step chain is the one given in
\eqref{eq:chiLow}. These checks establish agreement between the closed
all-level expression and the Perlmutter recursion through level four.

\section*{Declarations}
\noindent\textbf{Funding.}
This work was supported by the National Science Centre, Poland (NCN), under grant
no.~2023/49/B/ST2/01371. 

\noindent\textbf{Competing interests.}
The author declares no competing interests.

\medskip
\noindent\textbf{Data availability.}
No datasets were generated or analysed during the current theoretical study.

\medskip
\noindent\textbf{Author contributions.}
The author conceived the study, carried out the analysis and interpretation of the results, and prepared the manuscript.

\medskip
\noindent\textbf{Declaration of generative AI and AI-assisted technologies in the manuscript preparation process.}
During the preparation of this manuscript, the author used ChatGPT (OpenAI) to assist with language editing, LaTeX consistency 
checks, and preliminary checks of selected algebraic manipulations. The author has personally verified everything and assumes 
full responsibility for the final content of the manuscript.

\begingroup 
\setlength{\itemsep}{0pt}
\setlength{\parskip}{0pt}

\endgroup

\end{document}